\let\origbibliographystyle\bibliographystyle
\renewcommand{\bibliographystyle}[1]{%
  \IfFileExists{#1.bst}{\origbibliographystyle{#1}}{\origbibliographystyle{naturemag}}}

\documentclass[pdflatex,referee,sn-nature]{sn-jnl}%
\usepackage{mathtools}
\usepackage{upgreek}
\usepackage{hhline}
\usepackage{tocbasic}
\DeclareNewTOC{stoc}
\newcommand\entrywithprefix[2]{#1~#2\hfill-\hfill}
\DeclareTOCStyleEntry[numwidth=6em, entrynumberformat=\entrywithprefix{\figurename}]{tocline}{figure}
\DeclareTOCStyleEntry[numwidth=6em, entrynumberformat=\entrywithprefix{\tablename}]{tocline}{table}

\usepackage{graphicx}
\usepackage{multirow}
\usepackage{amsmath,amssymb,amsfonts}
\usepackage{amsthm}
\usepackage{mathrsfs}
\usepackage[title]{appendix}
\usepackage{xcolor}
\usepackage{textcomp}
\usepackage{manyfoot}
\usepackage{booktabs}
\usepackage{algorithm}
\usepackage{algorithmicx}
\usepackage{algpseudocode}
\usepackage{listings}
\usepackage{tikz}
\usepackage{placeins}

\graphicspath{{figures/}}

\begin{document}


\title[An Evaluation of Hot and Dry Compound Extremes in AI Climate Models]{An Evaluation of Hot and Dry Compound Extremes in AI Climate Models}

\author*[1]{\fnm{Ashley E.} \sur{Dwyer}}\email{adwyer@bu.edu}

\author[1,2]{\fnm{Elizabeth A.} \sur{Barnes}}

\affil[1]{\orgdiv{Department of Earth and Environment}, \orgname{Boston University}, \orgaddress{\city{Boston}, \country{USA}}}
\affil[2]{\orgdiv{Faculty of Computing and Data Sciences}, \orgname{Boston University}, \orgaddress{\city{Boston}, \country{USA}}}

\abstract{Hot and dry extremes that occur at the same time, in the same place, have long garnered attention due to their potential to significantly impact the environment, agriculture, and human health. Here, we provide a first look at their simulation in five AI climate models, as part of the first AI Model Intercomparison Project (AIMIP). We evaluate the simulated monthly frequencies in their raw form compared to observational products over the last 45 years, as well as after applying a simple bias correction. When analyzing raw frequencies, the AIMIP models better agree with observed frequencies compared to a subset of dynamical models from the Atmospheric Model Intercomparison Project due to reduced mean biases in the AI models. When bias corrected, both sets of models largely agree with observational frequencies. The AI models demonstrate realistic covariances between temperature and precipitation, despite never being directly trained to optimize cross-variable relationships. Overall, these results present a somewhat promising view of current AI climate models’ ability to simulate monthly-mean hot and dry compound extremes even though the models struggle with seasonality in some regions. Further improvement of extremes in AI climate models could prove the models’ applicability as an alternative or complement to dynamical models to reproduce compound events.}


\maketitle

\section{Introduction}

Hot and dry compound events lead to amplified effects on society and the environment \cite{Wu2021-tc, Mukherjee2022-tc, Meng2022-jr, Ridder2021-xh}. Health impacts of these events include increases in temperature related mortality \cite{Garcia-Herrera2010,Vaneckova2010-st} and stress on water resources \cite{Fink2004, Zuo2015-fm, Mosley2015-sw}. Economic losses can also result from hot and dry compound events impacts on crop yields \cite{Fink2004, Toreti2019-ys}. Critically, hot and dry compound events are projected to increase under future warming \cite{Zeng2024-lm,Pan2023-kb}. Thus, modeling and analyzing compound events are crucial for understanding their dynamics, frequencies, and impacts. 

Compound event analysis has proven difficult due to small sample sizes in observations and higher computational costs for sufficient samples in dynamical models \cite{Reddy2022-yg, Bevacqua2023-pm}. AI climate models provide a tantalizing alternative to circumvent sample size and computational costs limitations \cite{Rucker2026-kr,Schneider2024-nx}. For singular extremes, the ability of AI climate models to capture observational patterns is model-dependent. For example, AI models such as DLESyM struggle with fully capturing the magnitudes of the extremes \cite{Lehmann2026-rf}. ACE2 is shown to outperform dynamical models and NeuralGCM when capturing regional trends in temperature and drying extremes \cite{Rucker2026-kr}. Even with the growing evidence suggesting that AI models can simulate single variable extremes, it is still unclear to what extent they can capture compound extremes due to how they are trained. Specifically, the models' loss function typically computes errors over the individual output variables \cite{Watt-Meyer2025-ec,Cresswell-Clay2025-mg,Kochkov2024-mi,Yuval2026-gr,Brenowitz2025-ti,Hall2026-ao}, and so, does not explicitly prioritize cross-variable relationships (i.e. temperature and precipitation covariability) which can impact the presence, frequency, and variability of compound events \cite{Zscheischler2017-vb, Wu2013-io, Feng2021-zu}. 

Here, we evaluate whether five AI climate models can represent monthly hot and dry compound events from 1979-2025 and compare the results to observational/reanalysis records and five dynamical models. To do this, we focus on five AI models from the AI Model Intercomparison Project (AIMIP). AIMIP was designed to evaluate AI models’ ability to simulate the atmosphere, its varying statistics, and extremes under observed sea surface temperatures (SSTs) to gauge trust in AI climate models \cite{Henn2026-my}. AIMIP uses methodologies following the Coupled Model Intercomparison Project (CMIP) and the Atmospheric Model Intercomparison project (AMIP) to gather and compare AI climate models. Previous analyses of AIMIP models demonstrate that they can simulate historical climate and respond to forcings for single variables \cite{Henn2026-my}. Here, we diagnose whether they can simulate concurrent events between two variables when not explicitly trained to do so.

\section{Data and Methods}

\subsection{Data}

\subsubsection{AIMIP Models}

We evaluate hot and dry compound events in five AI models with varying architectures: ACE2.1-ERA5, cBottle-1.3, DLESyM, MD1.5, and NeuralGCM-HRD (Table 1). Variants of original models ACE2.1-ERA5, cBottle-1.3, and NeuralGCM-HRD were developed by their respective modeling groups to adhere to AIMIP requirements and methodologies. The AIMIP protocol specifies a fixed training period of 1979-2014 with a ten-year out-of-sample testing period from 2015-2025. Each model submitted a five-member ensemble to assess simulated natural variability (Henn et al. 2026 notes the necessity of a larger ensemble). Members were obtained through initial condition perturbations, use of a stochastic model, or parameter perturbations, depending on the AI model. The models were trained on ERA5 reanalysis and forced using monthly-mean sea surface temperatures (SST) and sea ice concentration (SIC). As specified in the AIMIP protocol, the included AI models do not use CO$_2$ concentrations or other anthropogenic radiative forces as inputs and do not have explicitly coupled ocean, land or sea ice components \cite{Henn2026-my}.

We use monthly 2-meter (2m) temperature and precipitation data from the five AI models for compound event analysis. The model fields are regridded to the target grid of 1-degree resolution following AIMIP methodology \cite{Henn2026-my}. ArchesWeather also submitted models to AIMIP, but it does not include a precipitation variable, so we do not evaluate the ArchesWeather family of models here. More details on the models’ design and training can be found in Henn et al. 2026 \cite{Henn2026-my}.

\begin{table}[h!]
\centering
\caption{AI Climate Models that are included in AIMIP. More details on model architecture can be found in \cite{Henn2026-my}}
\label{tab1}
\renewcommand{\arraystretch}{1.5}
\begin{tabular}{p{4cm} p{3cm} p{5cm}}
\hline
AI Model & Reference & Architecture \\
\hline
ACE2.1-ERA5 (variant of ACE2) & Watt-Meyer et al. 2025 \cite{Watt-Meyer2025-ec} & Deterministic SFNO-based emulator with 6-hour timestep. \\
\hline
cBottle-1.3 (variant of cBottle) & Brenowitz et al. 2025 \cite{Brenowitz2025-ti} & Diffusion model. Predicts 8 snapshots per day of state fields on a HEALPix \cite{Gorski2005-ux}. \\
\hline
Deep Learning Earth System Model (DLESyM) & Cresswell-Clay et al. 2025 \cite{Cresswell-Clay2025-mg} & Coupled CNNs built with convNeXt blocks and gated recurrent units. Model layers in U-Net framework. Generates autoregressive forecasts with 6-hour timesteps. \\
\hline
Monthly Diffusion at 1.5 degree resolution (MD1.5) & Hall and Molina, 2026 \cite{Hall2026-ao} & Autoregressive latent diffusion model with monthly timesteps.  \\
\hline
NeuralGCM-HRD (variant of NeuralGCM) & Kochkov et al. 2024, Yuval et al. 2026 \cite{Kochkov2024-mi, Yuval2026-gr} & Hybrid architecture combining differentiable solver for atmospheric dynamics with machine learning components for unresolved processes at 6-hour timesteps. \\
\hline
\end{tabular}
\renewcommand{\arraystretch}{1.5}
\end{table}

\subsubsection{Observational and Reanalysis Data}

We compare the AI model results to observations and reanalysis using the ECMWF Reanalysis Version 5 (ERA5) reanalysis dataset \cite{Hersbach2020-xk} and the Global Precipitation Climatology Project (GPCP) observational dataset \cite{Adler2003-cl}. We use ERA5 2m temperature and GPCP precipitation, as ERA5 precipitation trends do not fully capture the trends seen in observational products \cite{Adler2003-cl}. ERA5 2m temperature and GPCP precipitation datasets are regridded to 1-degree resolution to match AIMIP models. From here on out we use ‘observations’ to denote the ERA5 and GPCP fields when relevant.

\subsubsection{AMIP Models}

We compare the results from AIMIP to results from a subset of physics-based, dynamical models that were run as part of the Atmospheric Model Intercomparison Project (AMIP, \cite{Gates1999-ui,Eyring2016-ui}). Like the AI models, the AMIP simulations do not have an explicitly coupled ocean and atmosphere, and instead, simulate the atmospheric variables using prescribed sea surface temperatures and sea ice concentrations. Ensembles were made through slight perturbations to the initial atmospheric conditions, such as air temperature \cite{Gates1999-ui,Eyring2016-ui}.  Monthly 2m temperature and precipitation from 1979 to 2014 are utilized from 5 members in CESM2 \cite{esd-12-1393-2021,Danabasoglu2020-cx}, GISS-E2-1-G \cite{Kelley2020-xf}, IPSL-CM6-LR \cite{Boucher2020-du}, MIROC6 \cite{Tatebe2019-bk}, and NORCPM1 \cite{Bethke2021-ji}, all of which were similarly regridded to the 1-degree horizontal resolution. 

\subsection{Methods}

Here, we define hot and dry compound events when a high monthly temperature extreme occurs in the same month and grid cell as a low monthly precipitation extreme \cite{Zscheischler2020-dc}. We set the threshold for temperature and precipitation extremes using percentiles defined for each calendar month (90th and 10th percentile, respectively) based on data from 1979-2014 (training period). For analysis in the AIMIP and AMIP models, two sets of percentile thresholds are used: observational percentiles and percentiles quantified from each model and member separately. Observational percentiles are calculated from the observational datasets and aid in evaluating mean-state biases. Model-specific percentiles, on the other hand, act as a simple form of bias correction and aid in evaluating frequency errors when threshold biases are removed. A value of 1 is assigned to a grid cell and month to signify a compound event, and a value of 0 is assigned when there is not a compound event. Analysis is performed based on this binary calculation. As we compute separate percentile thresholds for every month, we evaluate compound events relative to their month across the year.

Compound events are evaluated as frequencies in each AI model in the training period (1979-2014) and testing period (2015-2024). Compound events in dynamical models (AMIP) are evaluated for 1979-2014 and observational compound events are calculated for the 1979-2014 and 2015-2024 periods using their observational percentiles.

\section{Results}

\begin{figure}[htbp!]
 \centering
        \includegraphics[width=1\textwidth]{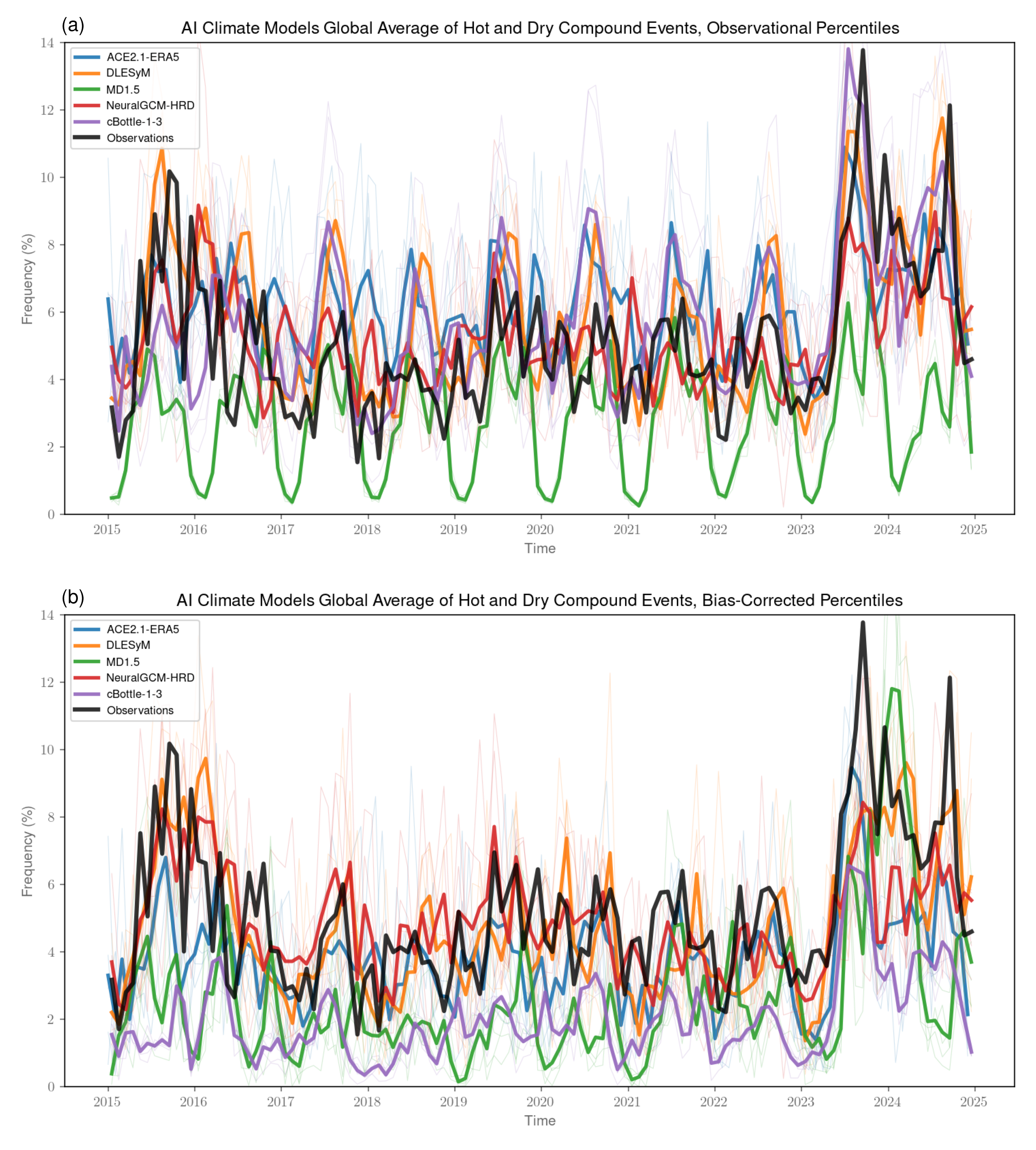}
 \caption{Globally-averaged frqeuency of compound events using (a) the observational percentiles for temperature and precipitaiton and (b) per-realization percentiles for bias-corrected frequencies of compound events. Global average does not include ocean grid cells. The observational frequency of hot and dry compound events is depicted by the black line.}
\label{fig1}
\end{figure}

Without bias-correction, the AI climate models’ compound event frequencies are more similar to observations than the subset of dynamical models investigated here (Figures \ref{fig1}a, \ref{SI-AIMIP_Train_Global_Avg_Timeseries}a, \ref{SI-AMIP_Train_Global_Avg_Timeseries}a). As the AI climate models are trained on ERA5 itself, they tend to have smaller mean-state biases than the dynamical models. Bias-correction, however, further improves hot and dry compound events in the AI climate models (and dynamical models) (Figures \ref{fig1}b, \ref{SI-AIMIP_Train_Global_Avg_Timeseries}b, \ref{SI-AMIP_Train_Global_Avg_Timeseries}b). Inability to capture mean-state trends leads to the underestimation of events, e.g., in the the bias-corrected frequencies for MD1.5 and cBottle-1.3 between 2015-2024 (Figure \ref{fig1}b). CO$_2$ has been found to impact AI models' ability to simulate mean-state trends \cite{Rucker2026-kr}, but AIMIP climate models do not incorporate CO$_2$ as a forcing \cite{Henn2026-my}. This likely impacts the overall trends in compound event frequencies as the observational global average has increased from 1979-2025 \cite{Wu2021-tc} (Figures \ref{fig1}, \ref{SI-AIMIP_Train_Global_Avg_Timeseries}).

\begin{figure}[htbp!]
 \centering
        \includegraphics[width=1\textwidth]{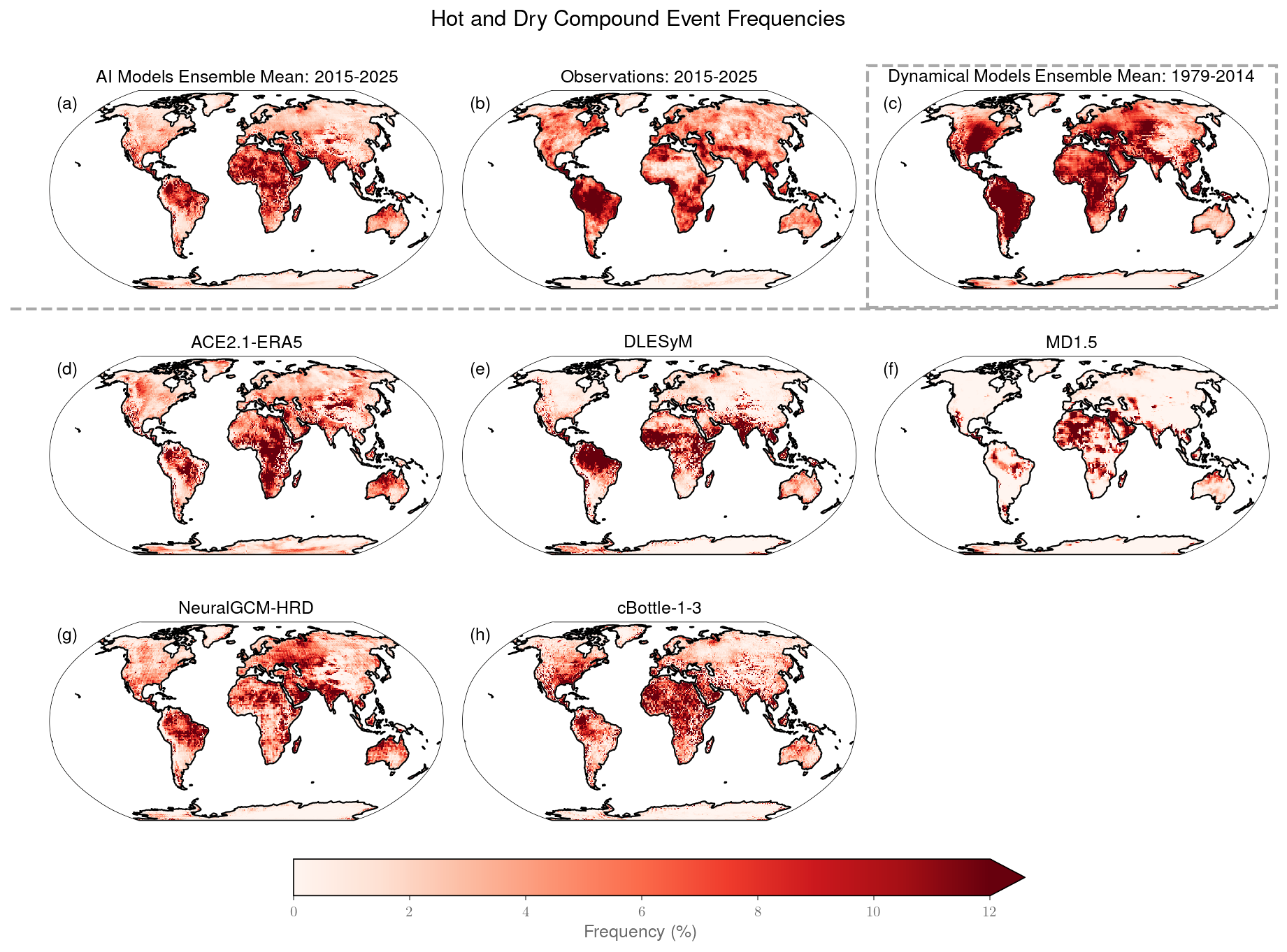}
 \caption{(a) The ensemble mean of the five AI climate models from 2015-2025 (testing set years). (b) Observational frequencies of compound events from 2015-2025. (c) The ensemble mean of the five dynamical models that are incorporated in this paper from 1979-2014. (d-h) Temporally averaged spatial frequencies of hot and dry compound events for the five AIMIP models from the observational percentiles.}
\label{fig2}
\end{figure}

The ensemble mean magnitudes of the raw AI model frequencies are more representative of observations than the dynamical models' ensemble mean (Figures \ref{fig2}, \ref{SI-AIMIP_Test_SpatialFrequencies_Obs_Diff}), but observational spatial patterns are better represented by the dynamical models when considering spatial correlation (0.25 for AI climate models, 0.40 for dynamical models). Most of the AI climate models’ raw compound event frequencies underestimate frequencies across the Northern Hemisphere (Figure \ref{fig2}e-h). The dynamical models’ frequencies have mean-states that are much larger than observational frequencies (Figure \ref{SI-AMIP_Train_SpatialFrequencies_Obs}). Bias-correction assists in correcting these patterns in both AI climate models and in dynamical models, leading the spatial patterns of the compound events to be more similar to observations (Figures \ref{SI-ObsFreqs}, \ref{SI-AIMIP_Test_SpatialFrequencies_BC_Diff}, \ref{SI-AIMIP_Test_SpatialFrequencies_BC}, \ref{SI-AIMIP_Train_SpatialFrequencies_Obs} \ref{SI-AIMIP_Train_SpatialFrequencies_BC}, \ref{SI-AMIP_Train_SpatialFrequencies_BC}) with spatial correlations ranging from 0.50 (dynamical models) to 0.53 (AI models).

\begin{figure}[htbp!]
 \centering
        \includegraphics[width=1\textwidth]{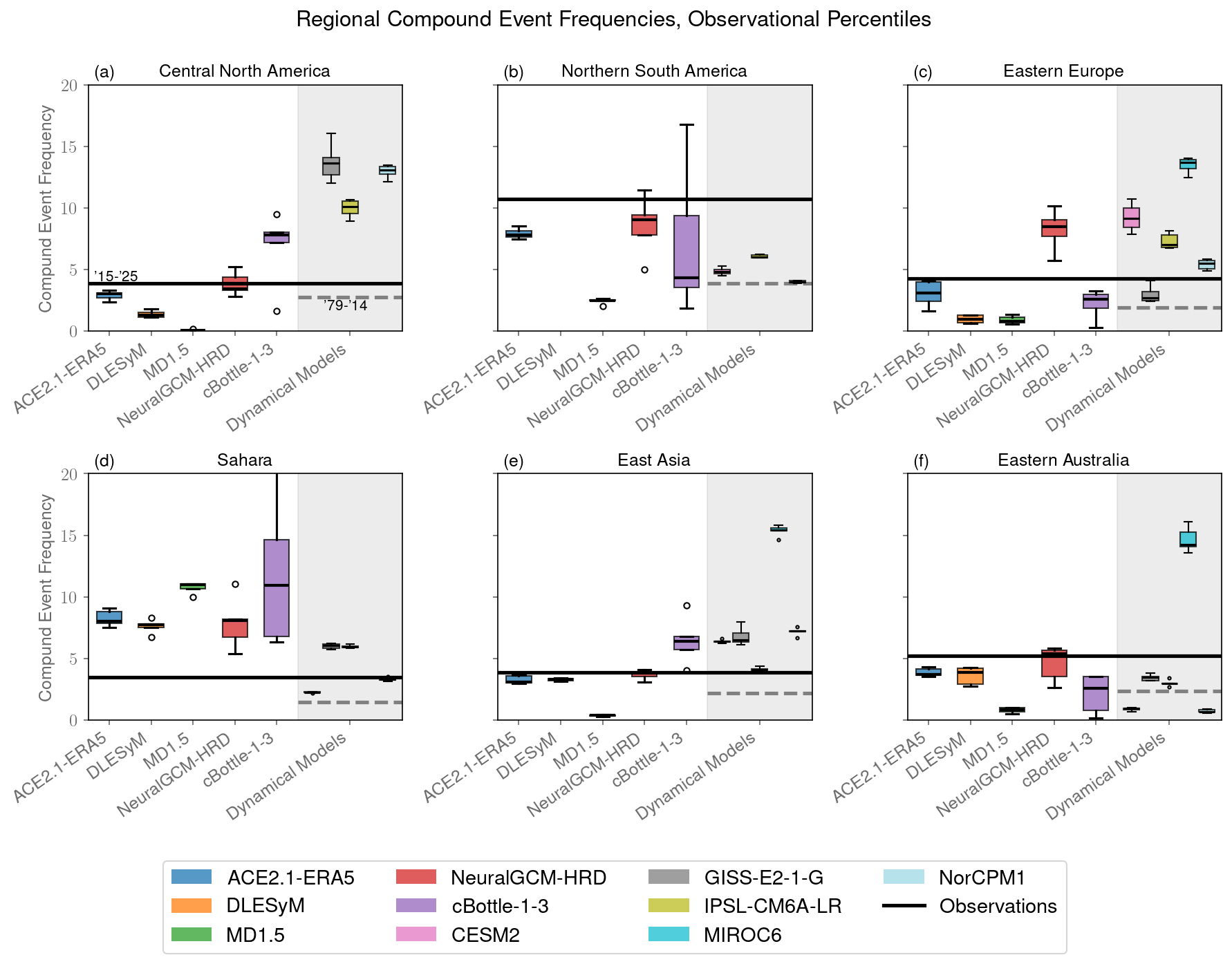}
 \caption{Compound event frequencies for six regions across each AIMIP model's five members. The black horizontal line indicates the observational compound event frequency for a specific region across the testing period. All dynamical models are included in the far right column. The gray background denotes that 1979-2014 was used for compound event calculation. The dashed line denotes the observational frequency during 1979-2014. We note that the compound event frequency for DLESyM, GISS-E2-1-G and MIROC6 in Northern South America are much higher than the y-axis maximum value, but for visibility do not expand our range. }
\label{fig3}
\end{figure}

Thus far, we have only explored the mean compound event frequencies across the AIMIP and AMIP models. We next analyze how models represent internal variability through their members, and how this compares to the dynamical models. We use box plots to display the regional intramodel variability in each AI and dynamical model by separating land areas into the IPCC AR6 regions \cite{Iturbide2020-ce}. We highlight six representative regions here and provide all other land regions with and without bias-correction, in the supplement (Figures \ref{fig3}, \ref{SI-AIMIP_Testing_AllRegionalFreqs_Obs}, \ref{SI-AIMIP_Testing_AllRegionalFreqs_BC}, \ref{SI-AMIP_Training_AllRegionalFreqs_Obs}, \ref{SI-AMIP_Training_AllRegionalFreqs_BC}, \ref{SI-AIMIP_Training_AllRegionalFreqs_Obs}, \ref{SI-AIMIP_Training_AllRegionalFreqs_BC}).

Most AI models do not exhibit a consistent increase or decrease in  member spread between raw and bias-corrected compound event frequencies, except for cBottle-1-3. cBottle-1.3 predicts snapshots of state fields that do not incorporate memory (i.e., the model does not rely on the day before to make predictions for the following day), which results in more variance between members before bias-correction (Figures \ref{fig3}, \ref{SI-AIMIP_Testing_AllRegionalFreqs_Obs}, \ref{SI-AIMIP_Testing_AllRegionalFreqs_BC}). This is unlike ACE2.1-ERA5, MD1.5 and DLESyM, and NeuralGCM-HRD which are more deterministic and do not have as much intramodel variance in raw or bias-corrected frequencies (Table \ref{tab1}, \cite{Henn2026-my}). Within every region, there is more intermodel variability in member spread between the AI climate models than the dynamical models (Figures \ref{fig3}, \ref{SI-AMIP_Training_AllRegionalFreqs_Obs}, \ref{SI-AMIP_Training_AllRegionalFreqs_BC}). However, in regions with a large member spread of compound event frequencies, this spread is not always indicative of the model’s ability to capture the observational frequencies (i.e., Sahara (SAH) region in raw frequencies, South American Monsoon (SAM) region in bias-corrected frequencies).

\begin{figure}[htbp!]
 \centering
        \includegraphics[width=1\textwidth]{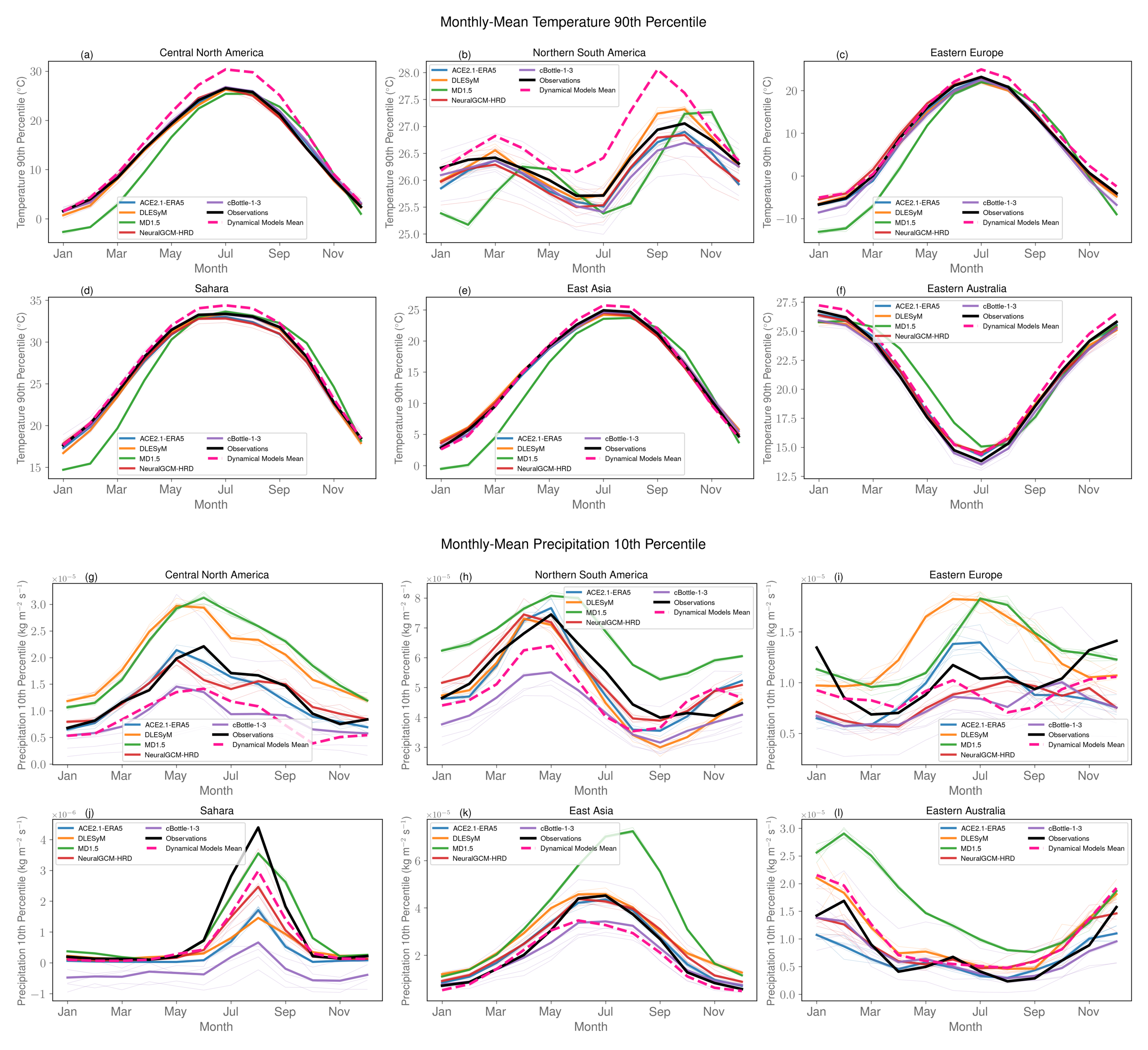}
 \caption{(a-f) Average monthly 90th percentile of temperature for six regions across each AIMIP model, with the black line signifying the observational percentile. (g-l) Same as (a-f) but for average monthly 10th percentile of precipitation. The pink dashed line indicates the ensemble mean percentiles for the dynamical models. }
\label{fig4}
\end{figure}

We now move from evaluating frequencies of compound events to exploring the annual cycle thresholds of temperature and precipitation. We analyze the 90th percentile of temperature and the 10th percentile of precipitation to evaluate the models’ ability to capture the individual extremes magnitude and seasonality (Figures \ref{fig4}, \ref{SI-GlobalAvgPercentiles} \ref{SI-AIMIPRegionalAvgTASPercentiles}). The included AI models do quite well at capturing unimodal distributions of the 90th percentile of temperature. This is also true for the dynamical models, with the exception of MIROC6 (Figure \ref{SI-RegionalAvgTASPercentilesAMIP}). For temperature distributions that are not unimodal, AI climate models are more reminiscent of observations in seasonality and magnitude than the dynamical models (i.e., NSA, NWS, CAF) likely due to their training (Figures \ref{fig4}, \ref{SI-AIMIPRegionalAvgTASPercentiles}, \ref{SI-RegionalAvgTASPercentilesAMIP}).

AI models, along with dynamical models, often cannot capture the sesaonality of the 10th percentile of precipitation when it is not in a unimodal or bimodal distribution (Figures \ref{fig4}, \ref{SI-AIMIPRegionalAvgPRPercentiles}, \ref{SI-RegionalAvgPRPercentilesAMIP}). Modeling precipitation is incredibly difficult in dynamical models \cite{Tapiador2019-ur, Fiedler2020-er} and continues to be difficult in the included AIMIP models at the monthly scale. Difficulty in simulating regional precipitation hinders AI climate models ability to represent compound events. For example, precipitation percentiles are greater, on average, than observations for central North America and eastern Europe for DLESyM and MD1.5 (Figure \ref{fig4}g, i). This leads to fewer compound events compared to observations due to wet biases within these two regions (Figure \ref{fig3}a, c).

\begin{figure}[htbp!]
 \centering
        \includegraphics[width=1\textwidth]{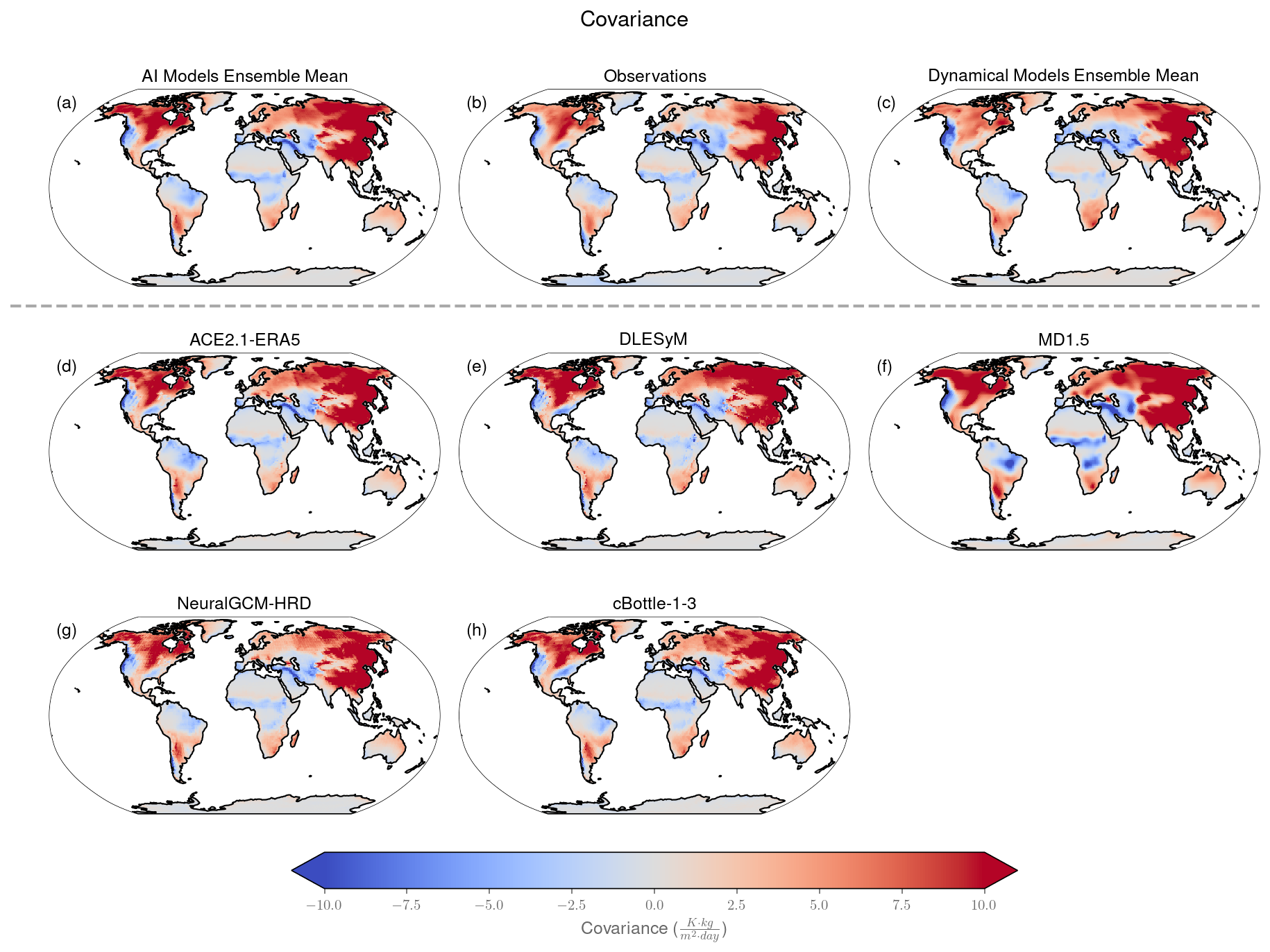}
 \caption{The covariance between temperature and precipitation for 1979-2014 for (a) the ensemble mean of the five AI models, (b) observations, (c) the ensemble mean of the five dynamical models and (d-h), each individual AI climate model. }
\label{fig5}
\end{figure}

AI climate models learn the covariance and correlations between temperature and precipitation despite cross-variable relationships not being prioritized during training (Figure \ref{fig5}, \ref{SI-AIMIP_Correlations_Training}, \ref{SI-AIMIP_Covariance_Differences}). In some regions, including the western coast of North America and south central South America, AI climate models match observational covariance better than the subset of dynamical models (Figures \ref{fig5}, \ref{SI-AIMIP_Covariance_Differences}, \ref{SI-AMIP_Covariance}, \ref{SI-AMIP_Covariance_Differences}). The learned relationship between temperature and precipitation is reflected in the bias-corrected compound event regional frequencies from 1979-2014 (the training set), where AI climate models’ frequencies are similar to observational frequencies (Figures \ref{SI-AIMIP_Train_Global_Avg_Timeseries}, \ref{SI-AIMIP_Training_AllRegionalFreqs_BC}). The underestimation of regional events between 2015-2024 (testing set) when bias-corrected (Figure \ref{SI-AIMIP_Testing_AllRegionalFreqs_BC}) likely originates from the lack of forced response (i.e., exclusion of CO$_2$) rather than from the relationship learned between the two variables.

\FloatBarrier
\section{Discussion and Conclusions}

Overall, the AI climate models are often able to obtain frequencies that are similar to observations (Figures \ref{fig1}, \ref{fig2}, \ref{fig3}). We further discuss the model-specific biases that arise due to differences in architecture.

We find that the diffusion models, cBottle-1.3 and MD1.5, do not capture observational frequencies as well as the other architectures (i.e., deterministic SFNO-based, coupled CNNs, hybrid architectures). MD1.5 often underestimates regional raw compound event frequencies (Figure \ref{SI-AIMIP_Testing_AllRegionalFreqs_Obs}), as does cBottle-1.3 for bias-corrected frequencies (Figure \ref{SI-AIMIP_Testing_AllRegionalFreqs_BC}). Model deviations from observations is driven by precipitation differences. MD1.5 often depicts wet biases when compared to observations and cBottle-1.3 has dry biases in many regions (Figure \ref{SI-Difference10thPercentPrecip}). Precipitation biases in the non-diffusion models are often smaller than in the diffusion models.

Through analysis of compound events in the first phase of the AI Model Intercomparison
Project (AIMIP), we demonstrate that AI models show promise at simulating hot and dry
compound events even though their training does not prioritize cross-variable relationships. The AI models can capture covariance between temperature and precipitation and simulate compound events over most regions globally. The choice of architecture when developing the AI climate models appears to impact how well they are able to represent compound events due to differences in precipitation representation. As sufficient sample sizes are difficult and computationally expensive to obtain for extreme event investigation, we demonstrate that AI climate models may provide a complement to the existing dynamical and observational datasets for compound event analysis.

\backmatter

\section*{Data availability}
AIMIP information and data can be found at \url{https://github.com/ai2cm/AIMIP}. Dynamical model ouptuts are taken from Pangeo CMIP6 Google Cloud Storage AMIP experiments and were accessed using Intake-ESM.

\section*{Code availability}

Code for the analyses in this article will be made available upon publication.

\section*{Supplementary data}
The supplementary material for this article can be found below.

\bibliography{references}

\section*{Funding}
This work was supported, in part by, by the National Science Foundation (NSF) Grant number AGS-2210068 and by the Global Water Security Center through DoD HQ00342420014


\section*{AI Disclosure}

Claude Code (anthropic) was used to assist in generating the code for the experiments described in this project, as well as for creating publication figures. The authors reviewed and verified the content of the code repository and take responsibility for their accuracy and correctness.

\section*{Competing Interest}

The authors declare no competing interests.

\clearpage
\setcounter{section}{0}\setcounter{figure}{0}\setcounter{table}{0}\setcounter{equation}{0}
\renewcommand\thesection{S\arabic{section}}
\renewcommand\thefigure{S\arabic{figure}}
\renewcommand\thetable{S\arabic{table}}
\renewcommand\theequation{S\arabic{equation}}
\renewcommand\theHsection{S\arabic{section}}
\renewcommand\theHfigure{S\arabic{figure}}
\renewcommand\theHtable{S\arabic{table}}
\renewcommand\theHequation{S\arabic{equation}}
\let\mainaddcontentsline\addcontentsline
\renewcommand{\addcontentsline}[3]{\mainaddcontentsline{stoc}{#2}{#3}}

\begin{center}
    {\LARGE \bf Supplemental Information for ``An Evaluation of Hot and Dry Compound Extremes in AI Climate Models"}
\end{center}
\vspace{-0.5cm}

\begin{center}
    {\large Ashley E. Dwyer$^{1}$ and Elizabeth A. Barnes$^{1,2}$}

    $^{1}$Department of Earth and Environment, Boston University, Boston, USA

    $^{2}$Faculty of Computing and Data Sciences, Boston University, Boston, USA
\end{center}

\textbf{Contents of this file:}
\begin{enumerate}
    \item Figures S1 to S26
\end{enumerate}

\clearpage

\begin{figure}
 \centering
        \includegraphics[width=1\textwidth]{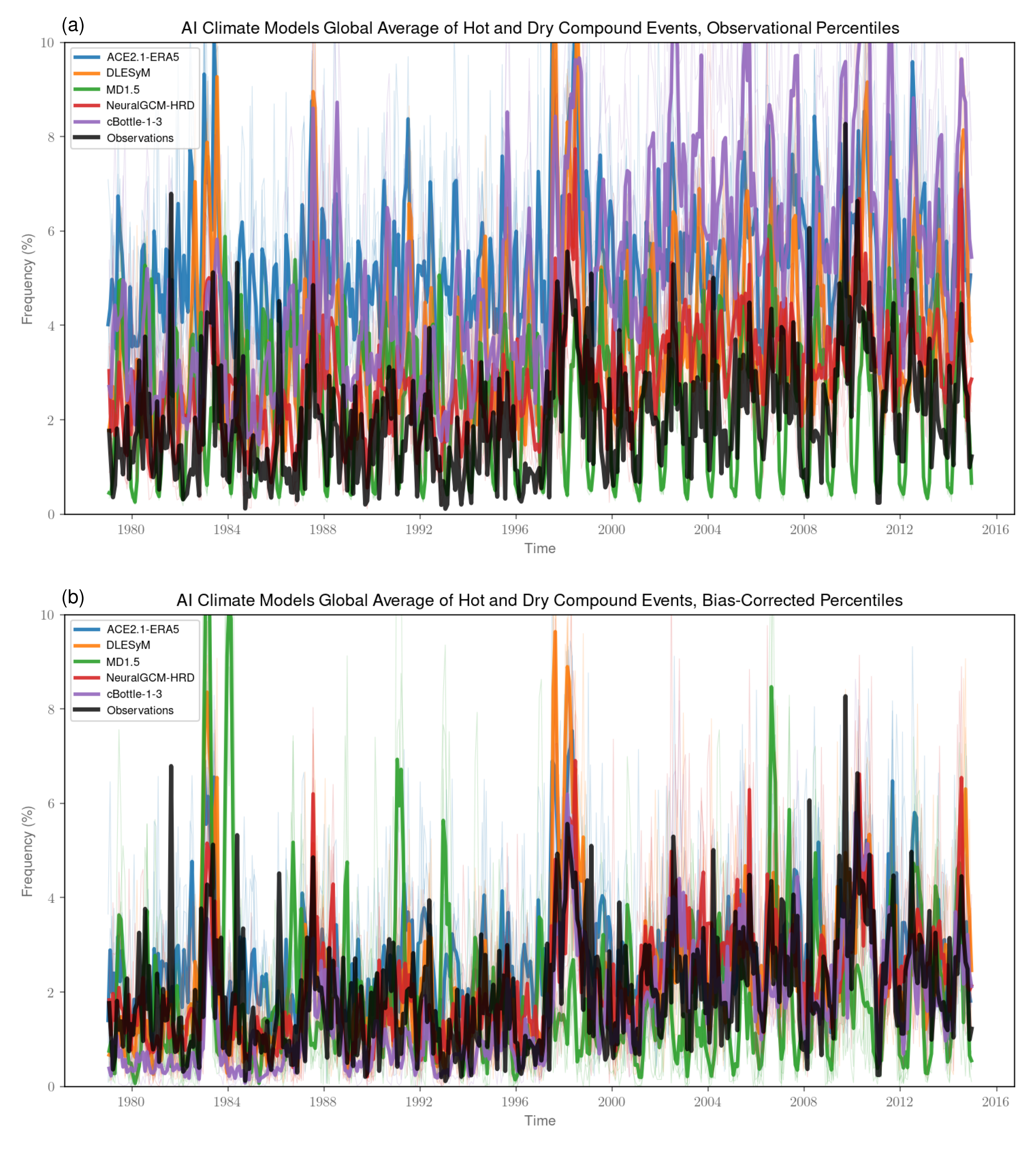}
 \caption{Same as in Figure 1, but with the training set for the AIMIP models.}
\label{SI-AIMIP_Train_Global_Avg_Timeseries}
\end{figure}

\begin{figure}
 \centering
        \includegraphics[width=1\textwidth]{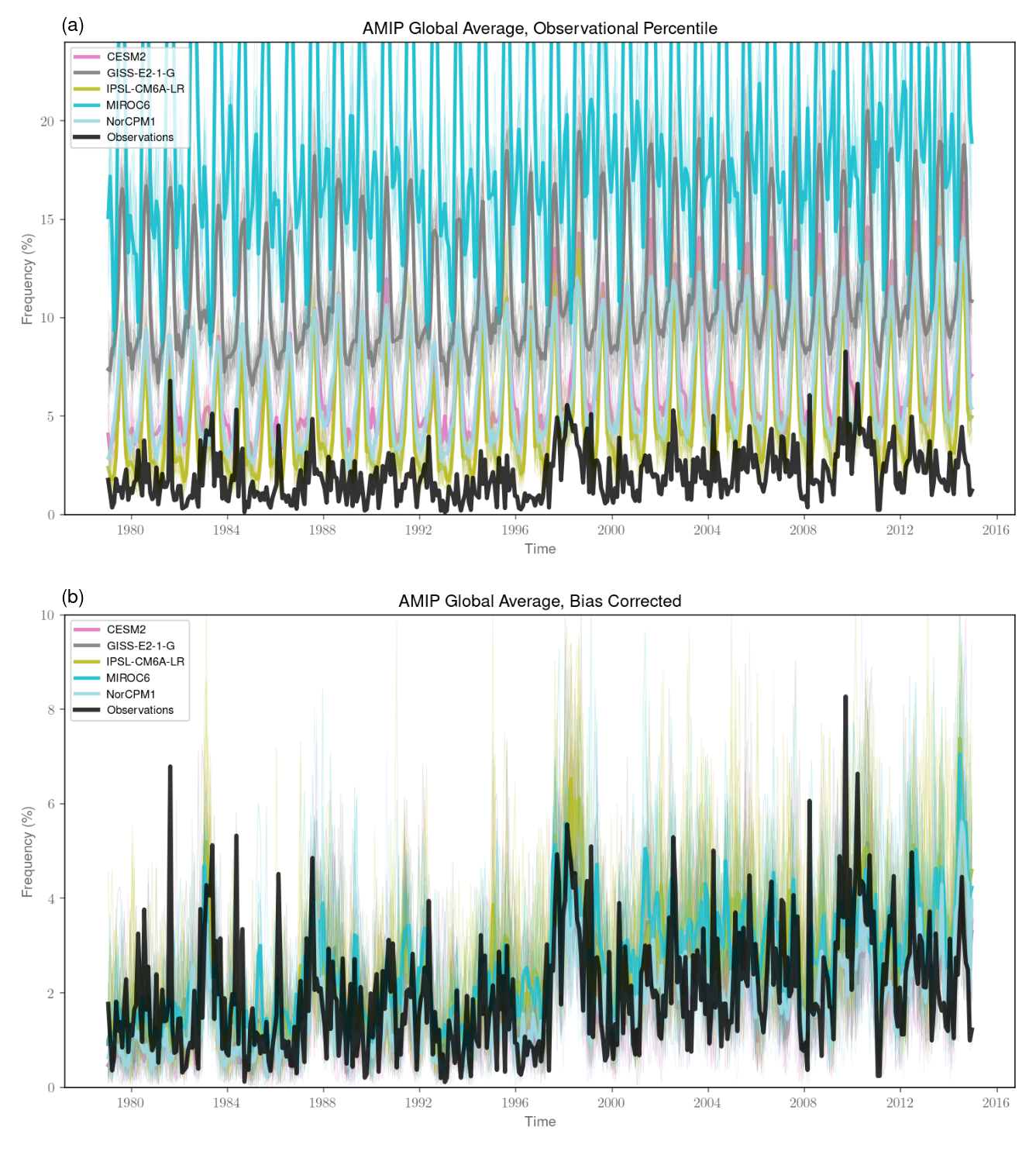}
 \caption{Same as in Figure 1, but with the training set years (1979-2014) for the AMIP models.}
\label{SI-AMIP_Train_Global_Avg_Timeseries}
\end{figure}

\begin{figure}
 \centering
        \includegraphics[width=1\textwidth]{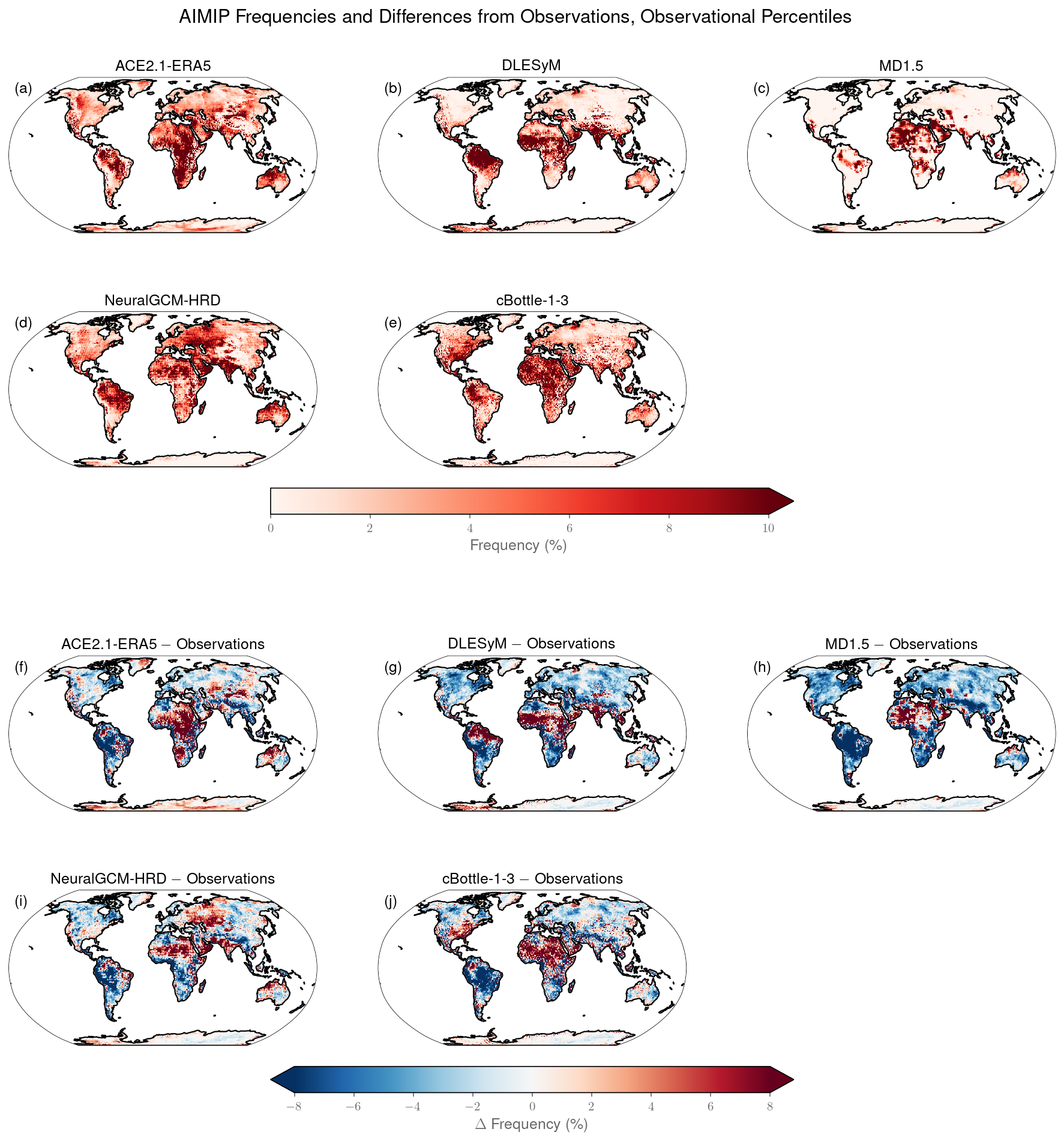}
 \caption{Same as in Figure 2, with difference from observations.}
\label{SI-AIMIP_Test_SpatialFrequencies_Obs_Diff}
\end{figure}

\begin{figure}
 \centering
        \includegraphics[width=1\textwidth]{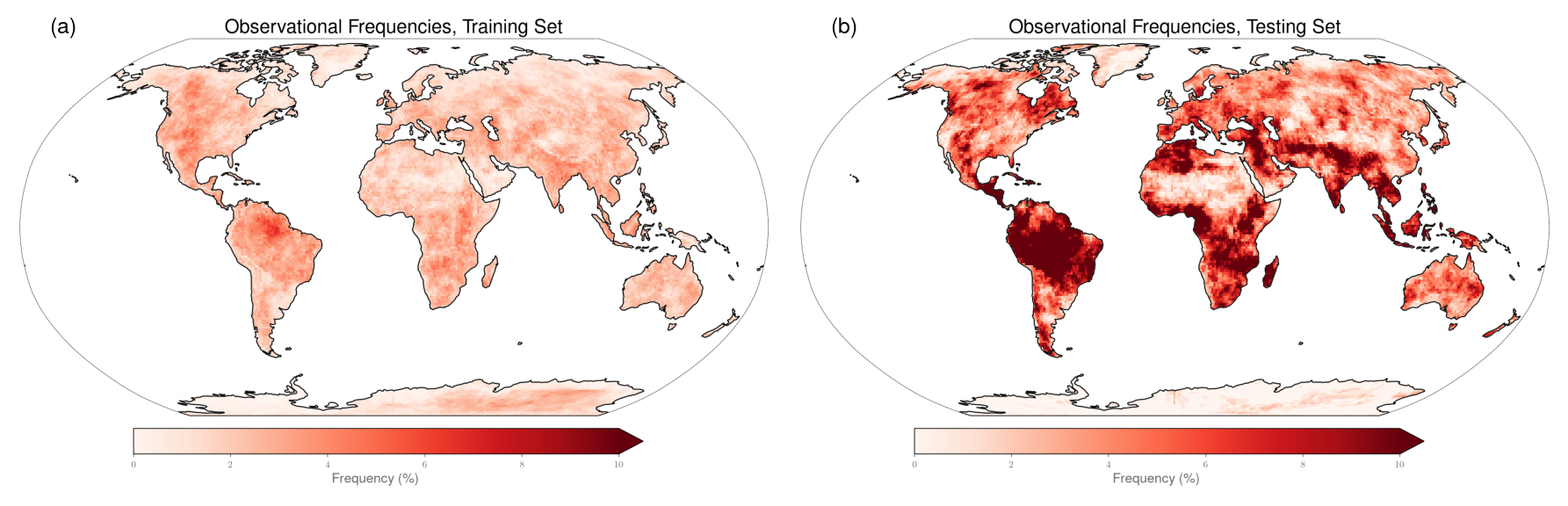}
 \caption{Observational frequencies of hot and dry compound events for (a) training set years of 1979-2014 and (b) test set years of 2015-2024.}
\label{SI-ObsFreqs}
\end{figure}

\begin{figure}
 \centering
        \includegraphics[width=1\textwidth]{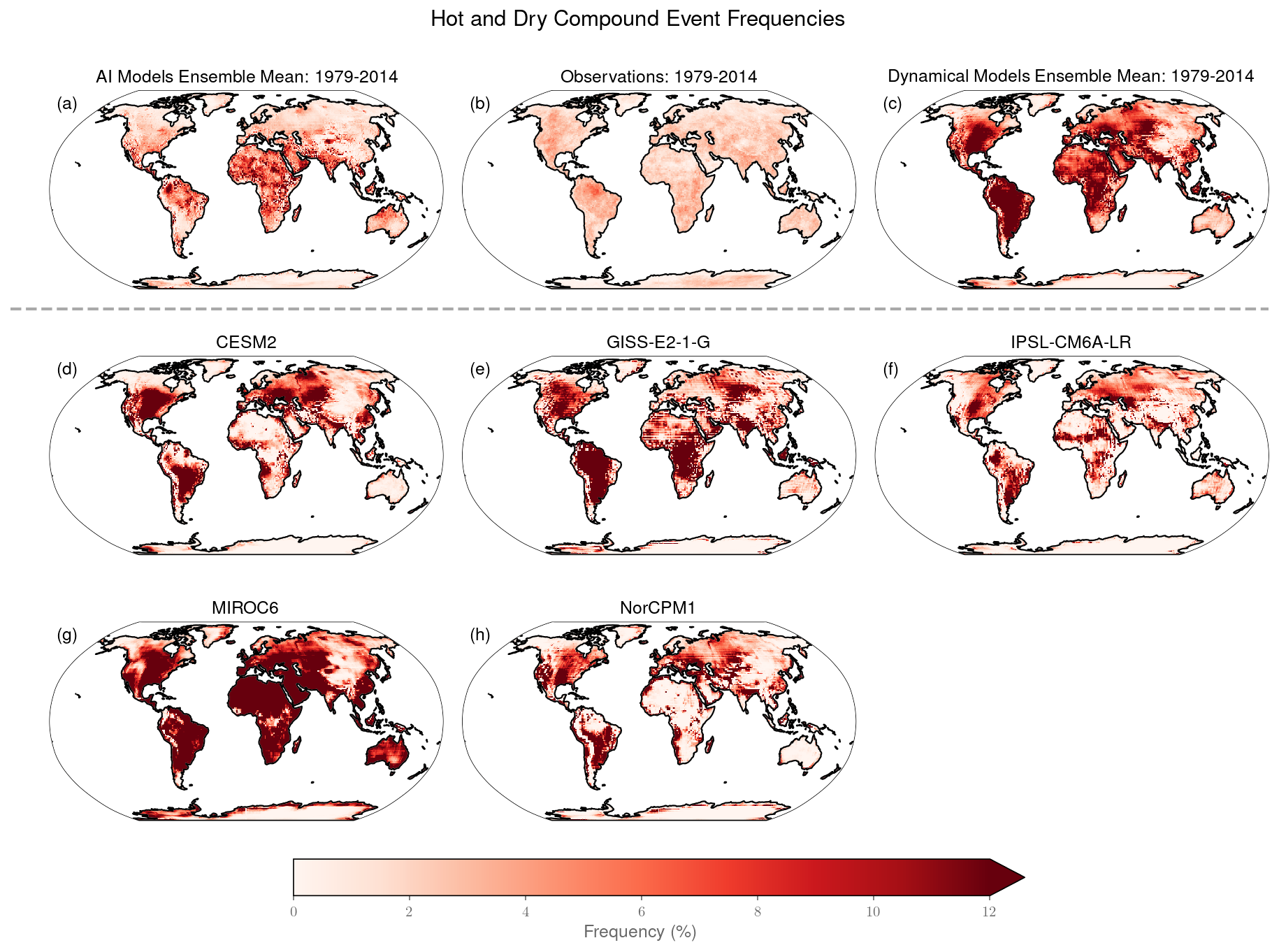}
 \caption{Same as in Figure 2, but with the training set years (1979-2014) for the AMIP models using observational percentiles.}
\label{SI-AMIP_Train_SpatialFrequencies_Obs}
\end{figure}

\begin{figure}
 \centering
        \includegraphics[width=1\textwidth]{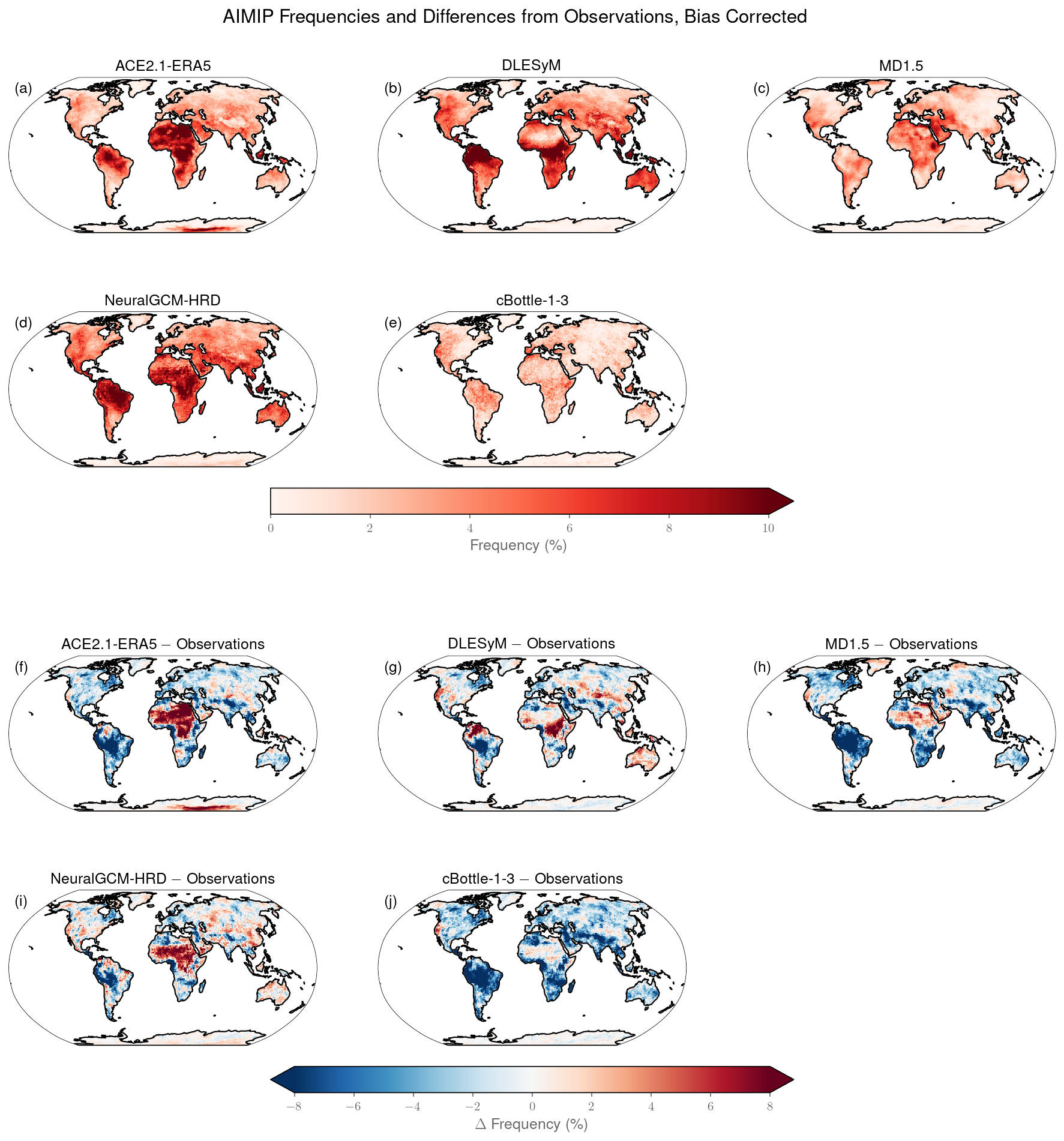}
 \caption{Same as in Figure 2, but using per-realization percentiles for bias correction, with differences from observations.}
\label{SI-AIMIP_Test_SpatialFrequencies_BC_Diff}
\end{figure}

\begin{figure}
 \centering
        \includegraphics[width=1\textwidth]{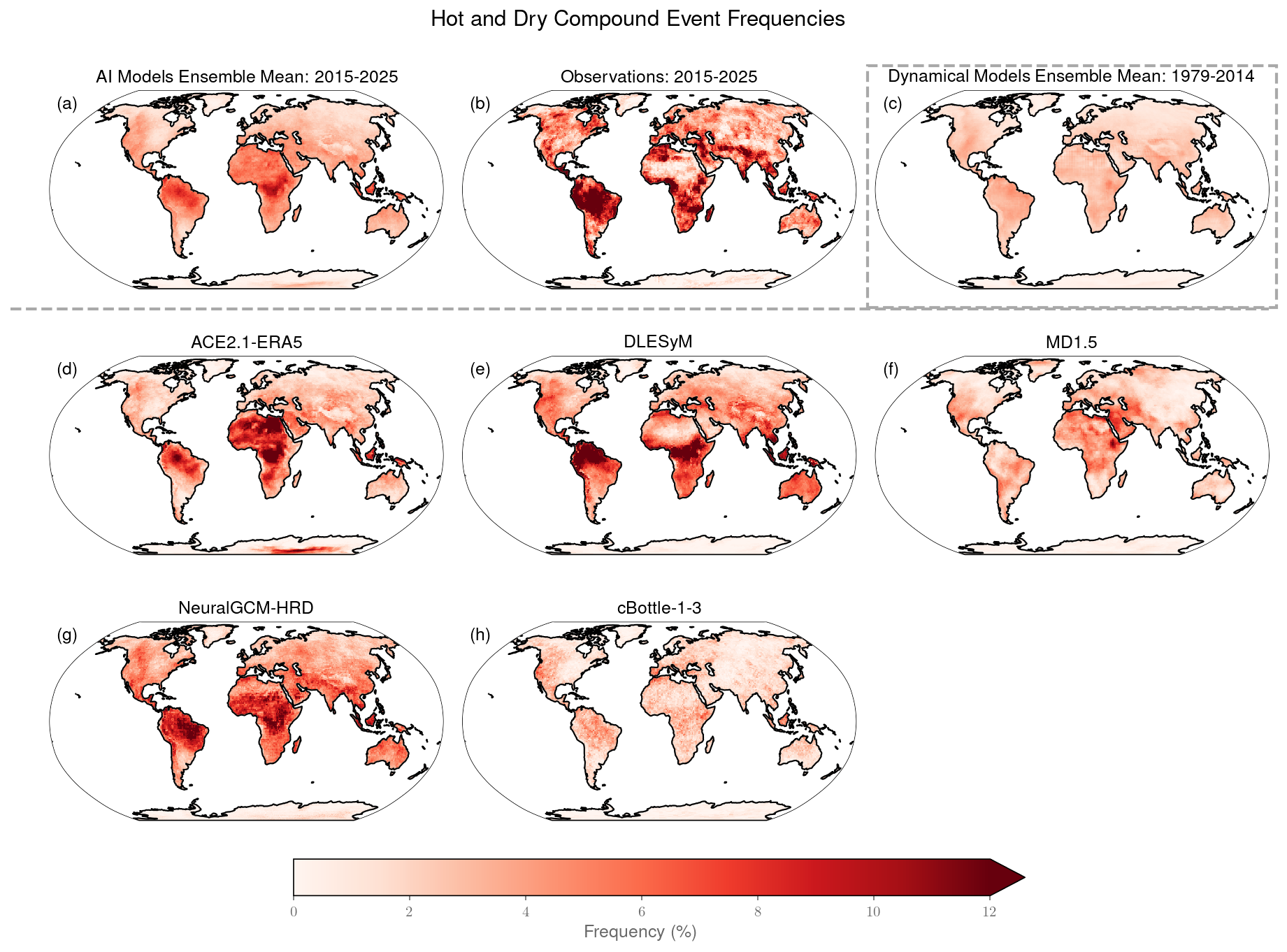}
 \caption{Same as in Figure 2, but using per-realization percentiles for bias correction.}
\label{SI-AIMIP_Test_SpatialFrequencies_BC}
\end{figure}

\begin{figure}
 \centering
        \includegraphics[width=1\textwidth]{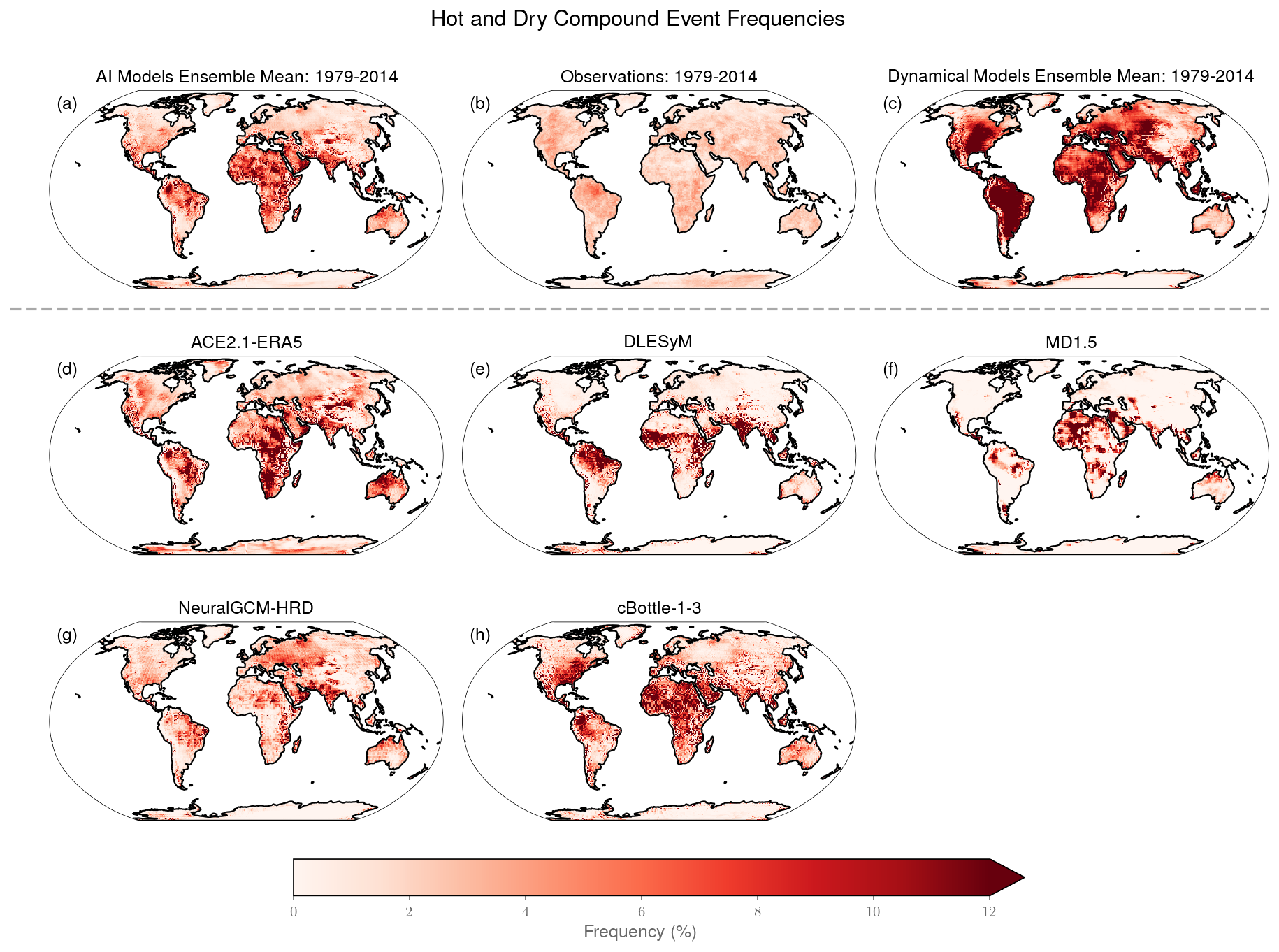}
 \caption{Same as in Figure 2, but with the training set years (1979-2014) for the AIMIP models using observational percentiles.}
\label{SI-AIMIP_Train_SpatialFrequencies_Obs}
\end{figure}

\begin{figure}
 \centering
        \includegraphics[width=1\textwidth]{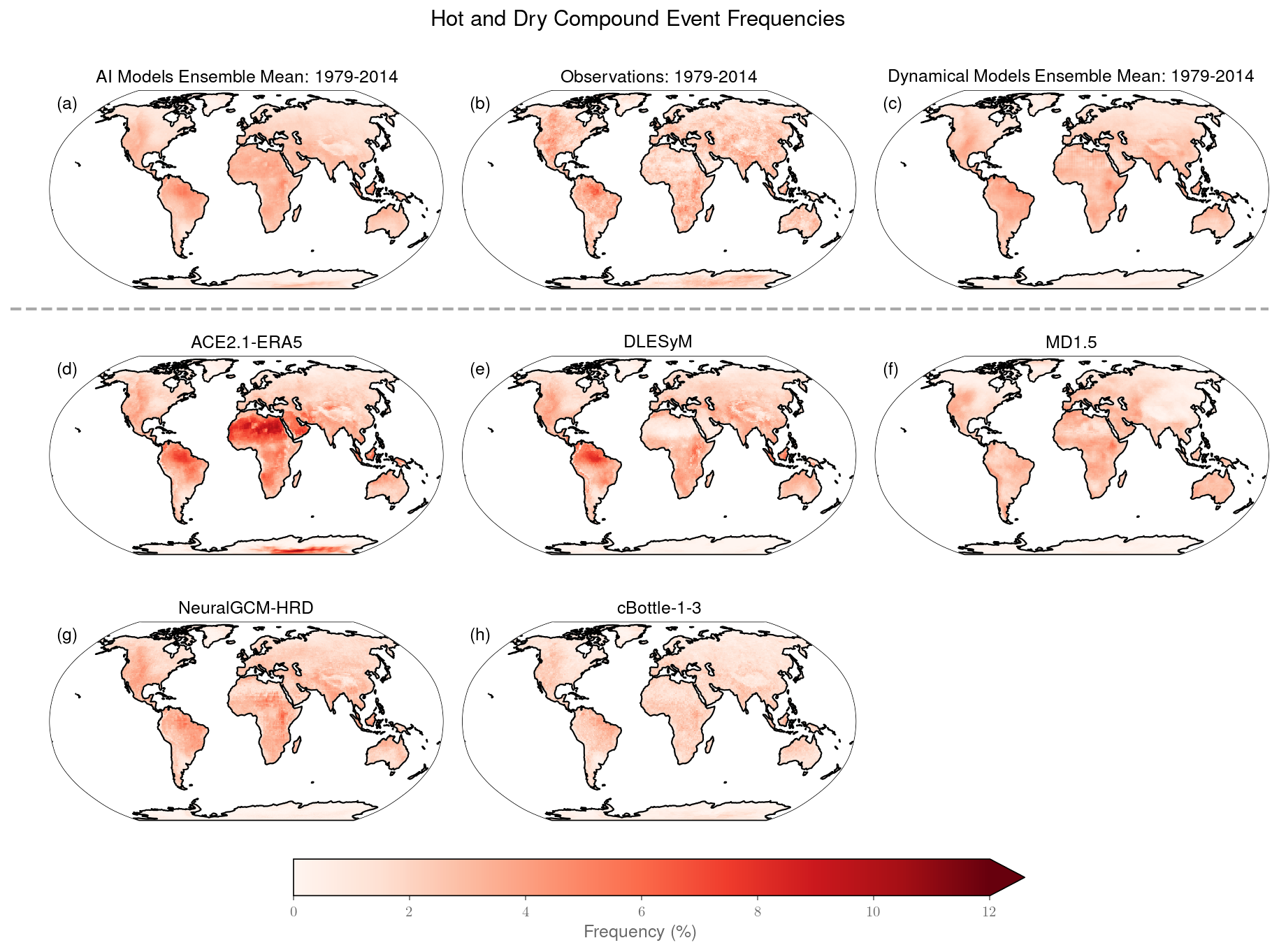}
 \caption{Same as in Figure 2, but with the training set years (1979-2014) for the AIMIP models using per-realization percentiles for bias correction.}
\label{SI-AIMIP_Train_SpatialFrequencies_BC}
\end{figure}

\begin{figure}
 \centering
        \includegraphics[width=1\textwidth]{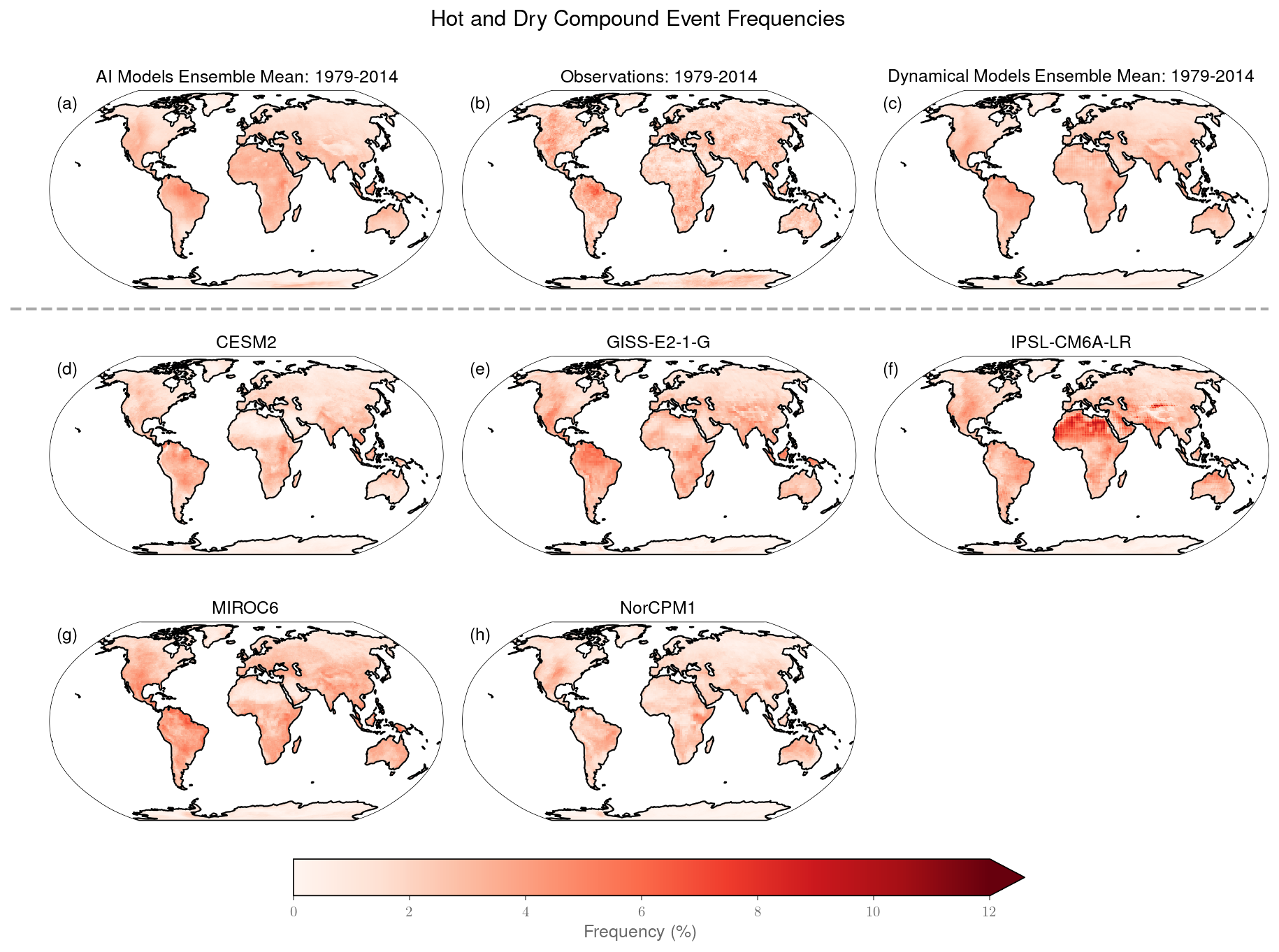}
 \caption{Same as in Figure 2, but with the training set years (1979-2014) for the dynamical models using per-realization percentiles for bias correction.}
\label{SI-AMIP_Train_SpatialFrequencies_BC}
\end{figure}

\begin{figure}
 \centering
        \includegraphics[width=0.8\textwidth]{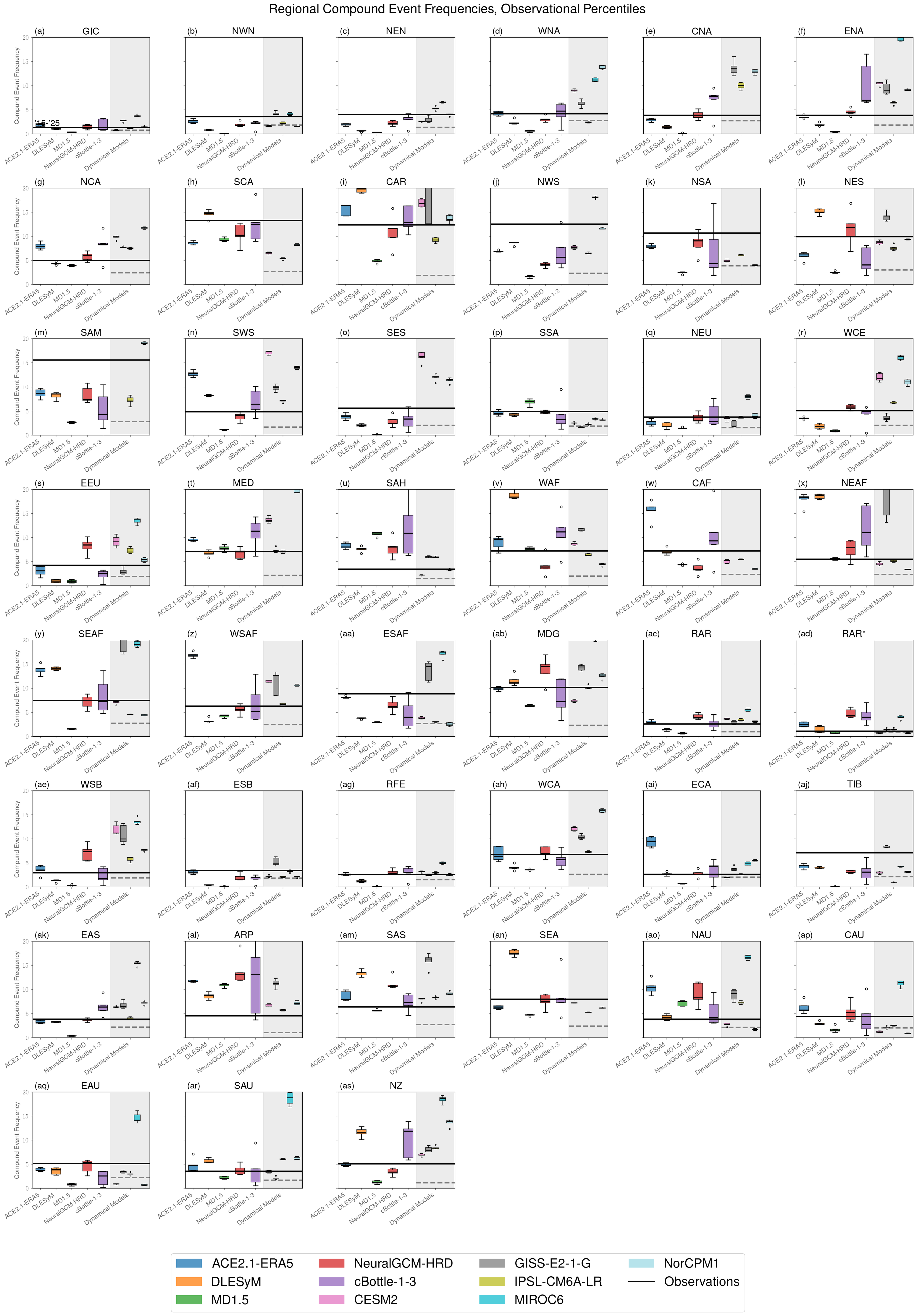}
 \caption{Same as in Figure 3, but for all regions within the testing set for observational percentiles.}
\label{SI-AIMIP_Testing_AllRegionalFreqs_Obs}
\end{figure}

\begin{figure}
 \centering
        \includegraphics[width=0.8\textwidth]{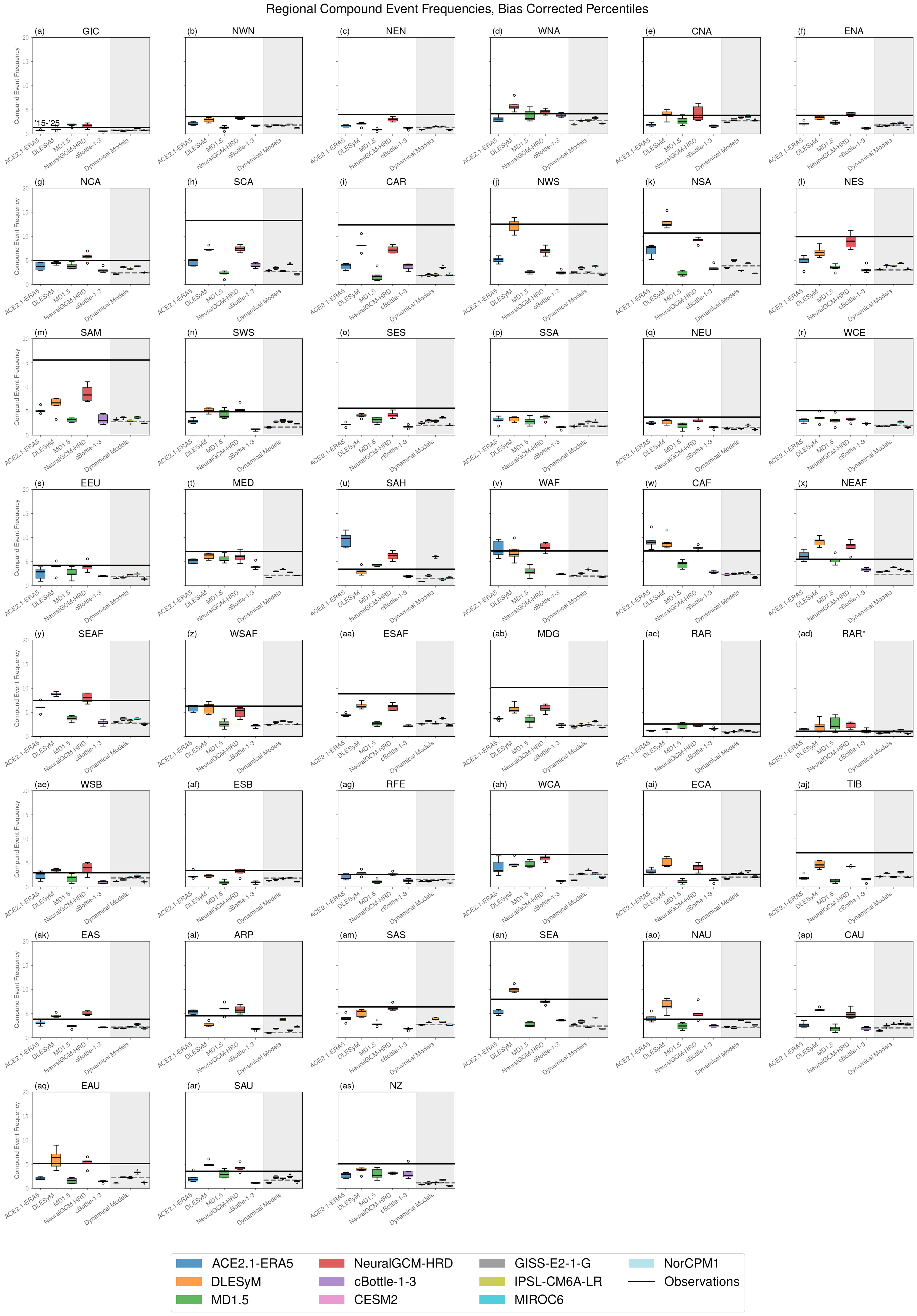}
 \caption{Same as in Figure 3, but for all regions within the testing set for bias-corrected percentiles.}
\label{SI-AIMIP_Testing_AllRegionalFreqs_BC}
\end{figure}

\begin{figure}
 \centering
        \includegraphics[width=0.8\textwidth]{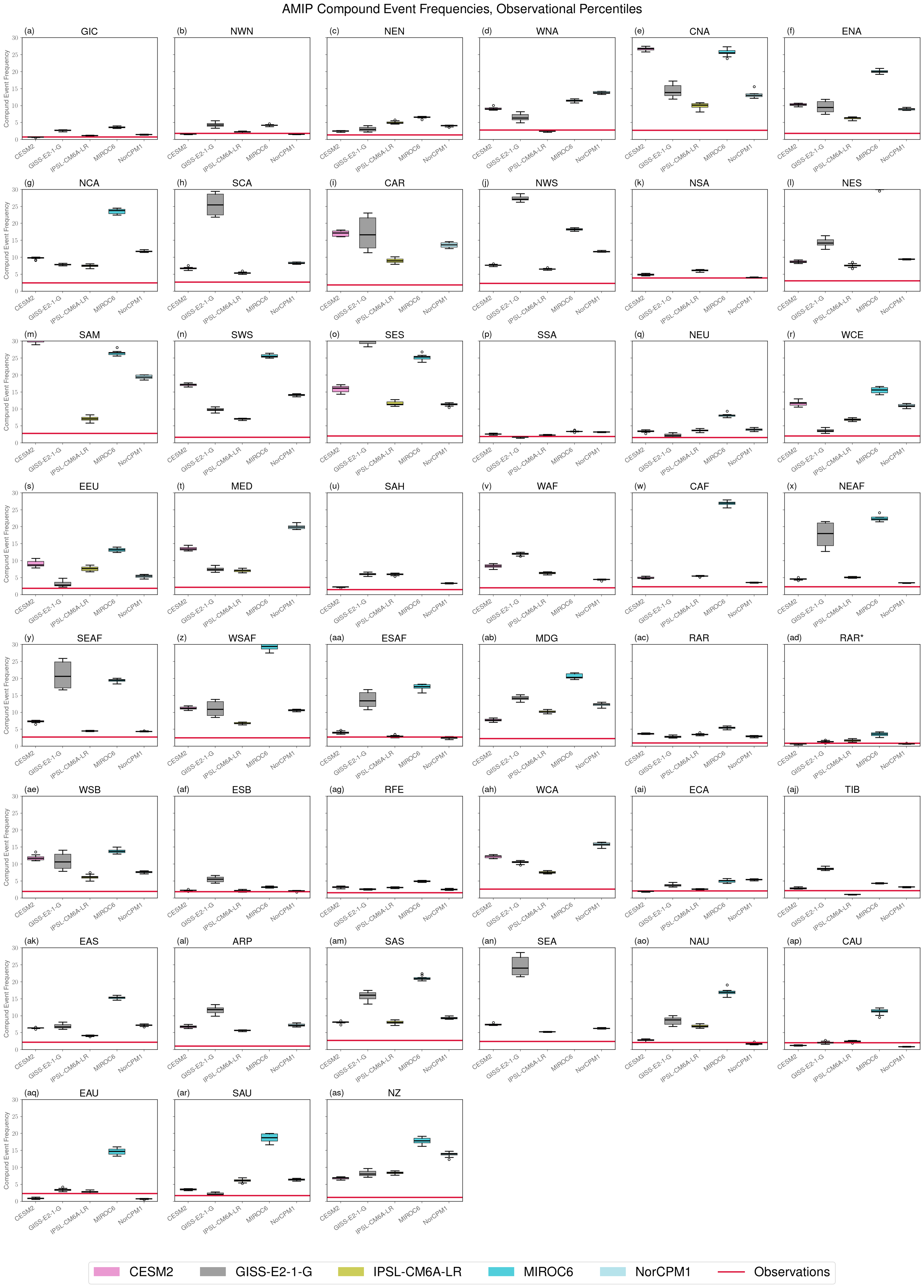}
 \caption{Same as in Figure 3, but for all regions within the training set for observational percentiles in AMIP models. We note that in some models and in some regions that the frequency of compound events is larger than our y-axis and not visible. For visibility we do not expand our y-axis to accommodate the majority of frequencies that are visible.}
\label{SI-AMIP_Training_AllRegionalFreqs_Obs}
\end{figure}

\begin{figure}
 \centering
        \includegraphics[width=0.8\textwidth]{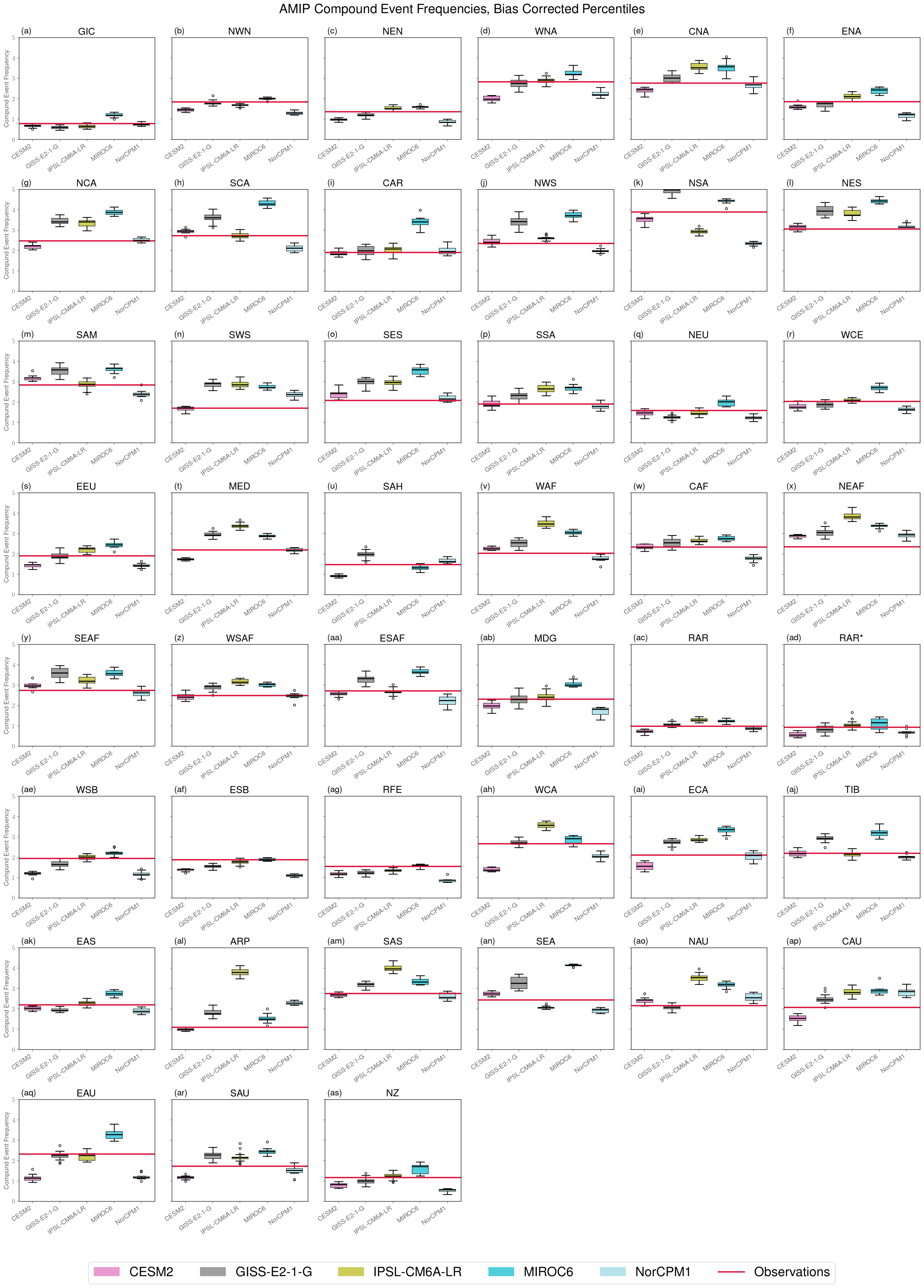}
 \caption{Same as in Figure 3, but for all regions within the training set for bias-corrected percentiles in AMIP models.}
\label{SI-AMIP_Training_AllRegionalFreqs_BC}
\end{figure}

\begin{figure}
 \centering
        \includegraphics[width=0.8\textwidth]{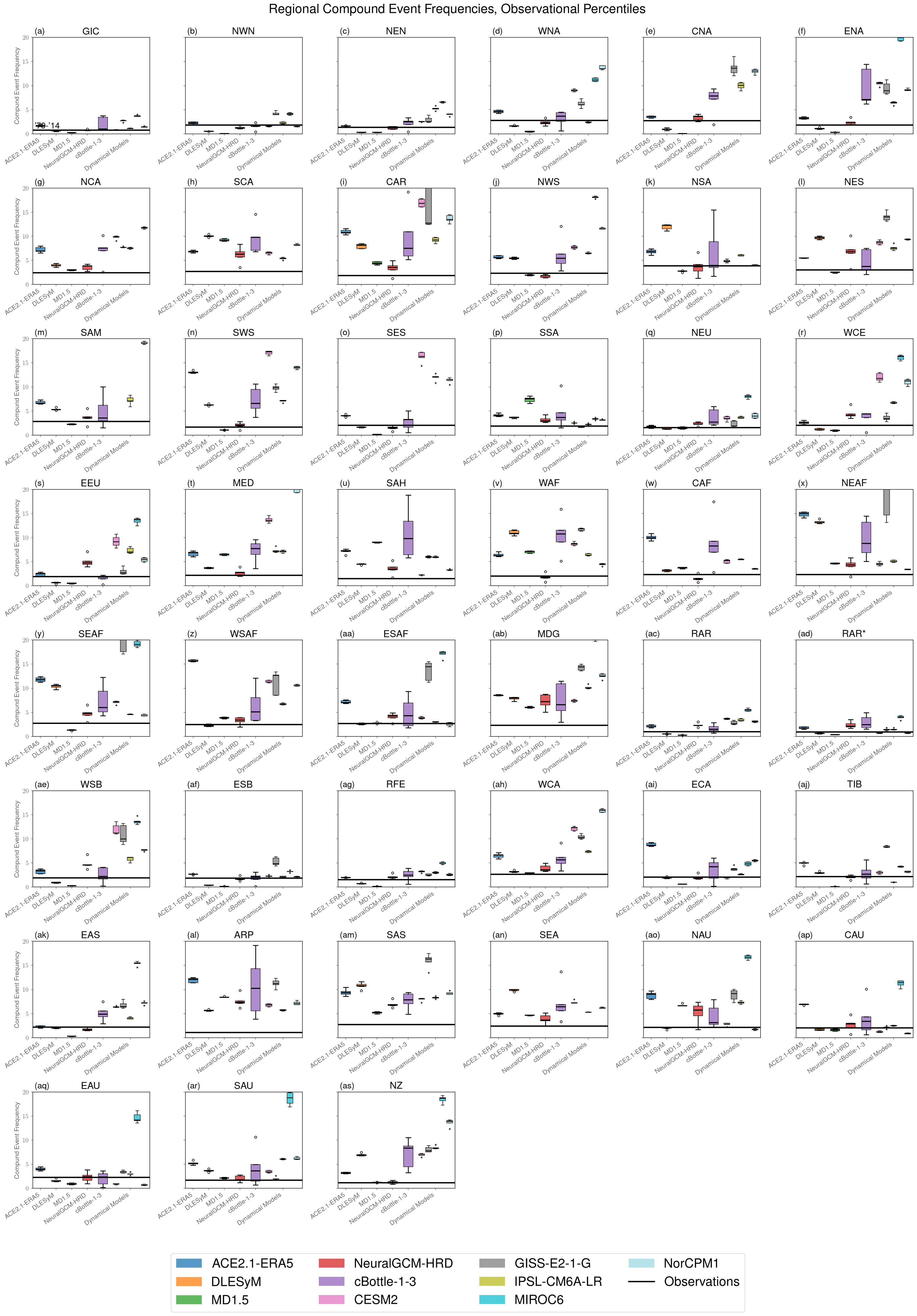}
 \caption{Same as in Figure 3, but for all regions within the training set for observational percentiles in AIMIP models.}
\label{SI-AIMIP_Training_AllRegionalFreqs_Obs}
\end{figure}

\begin{figure}
 \centering
        \includegraphics[width=0.8\textwidth]{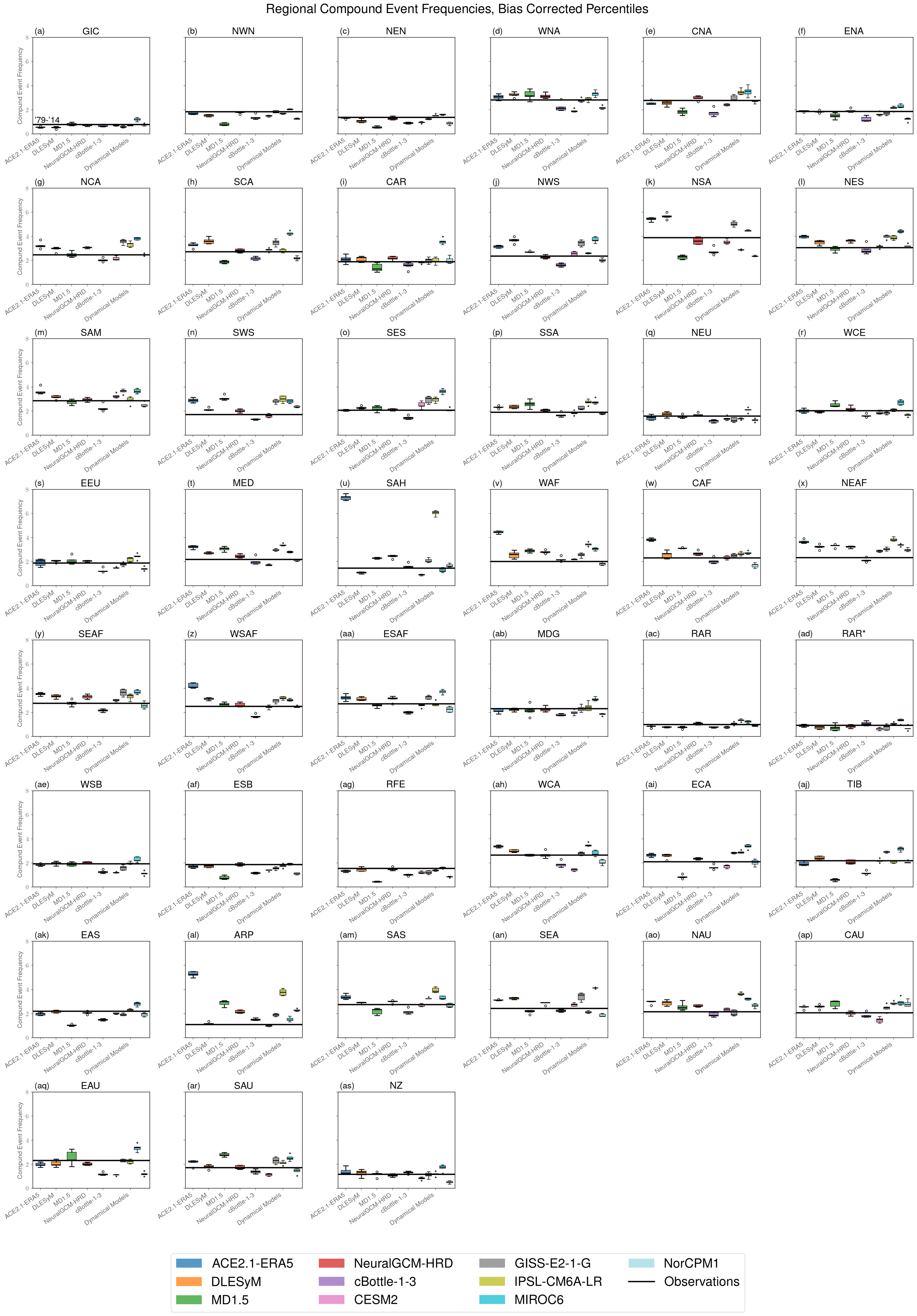}
 \caption{Same as in Figure 3, but for all regions within the training set for bias-corrected percentiles in AIMIP models.}
\label{SI-AIMIP_Training_AllRegionalFreqs_BC}
\end{figure}

\begin{figure}
 \centering
        \includegraphics[width=1\textwidth]{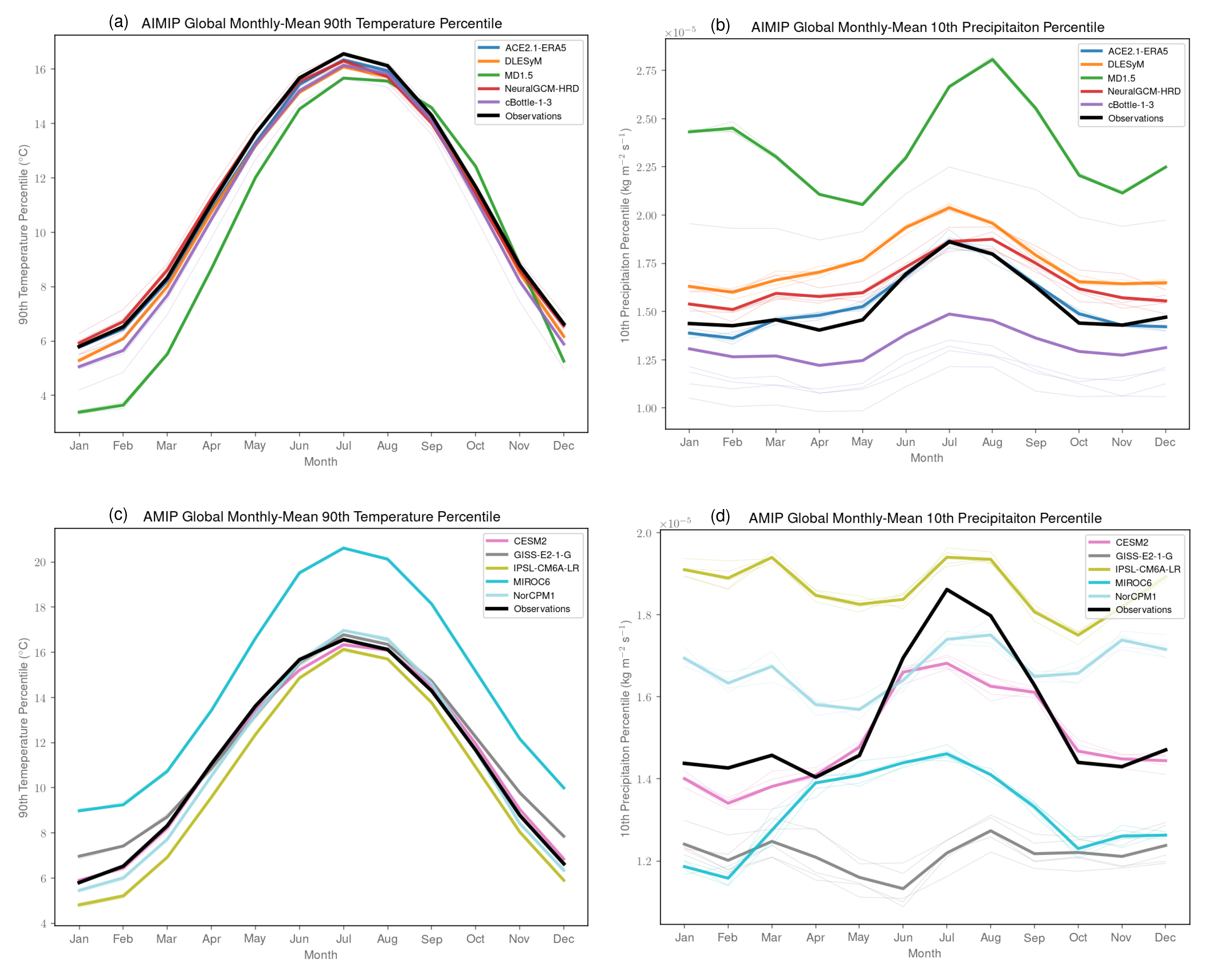}
 \caption{The global average over land areas of the (a, c) 90th percentile of temperature and the (b, d) 10th percentile of precipitation for AIMIP and AMIP models.}
\label{SI-GlobalAvgPercentiles}
\end{figure}

\begin{figure}
 \centering
        \includegraphics[width=1\textwidth]{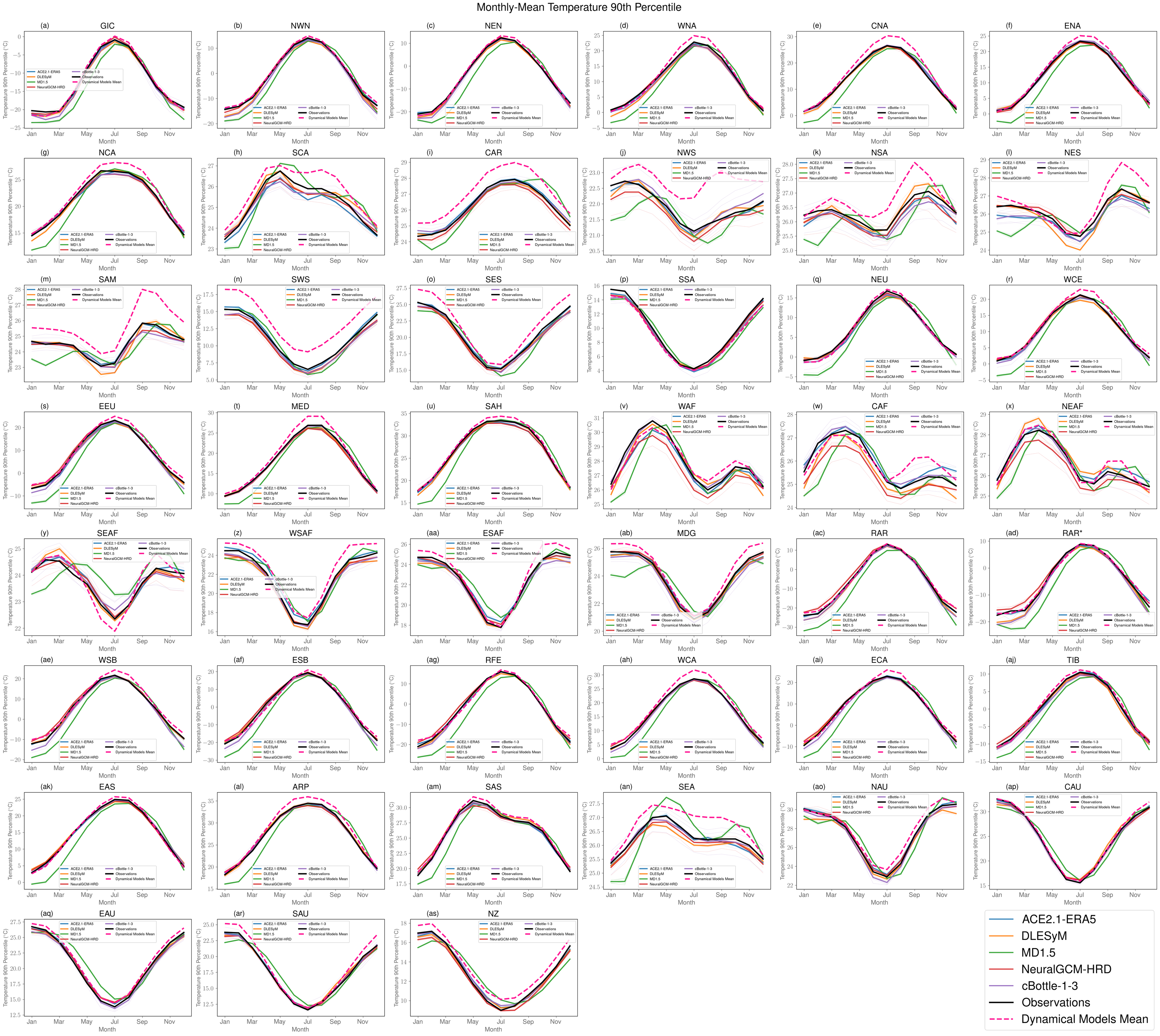}
 \caption{As in Figure 4, but for all regions for the 90th percentile of temperature.}
\label{SI-AIMIPRegionalAvgTASPercentiles}
\end{figure}

\begin{figure}
 \centering
        \includegraphics[width=1\textwidth]{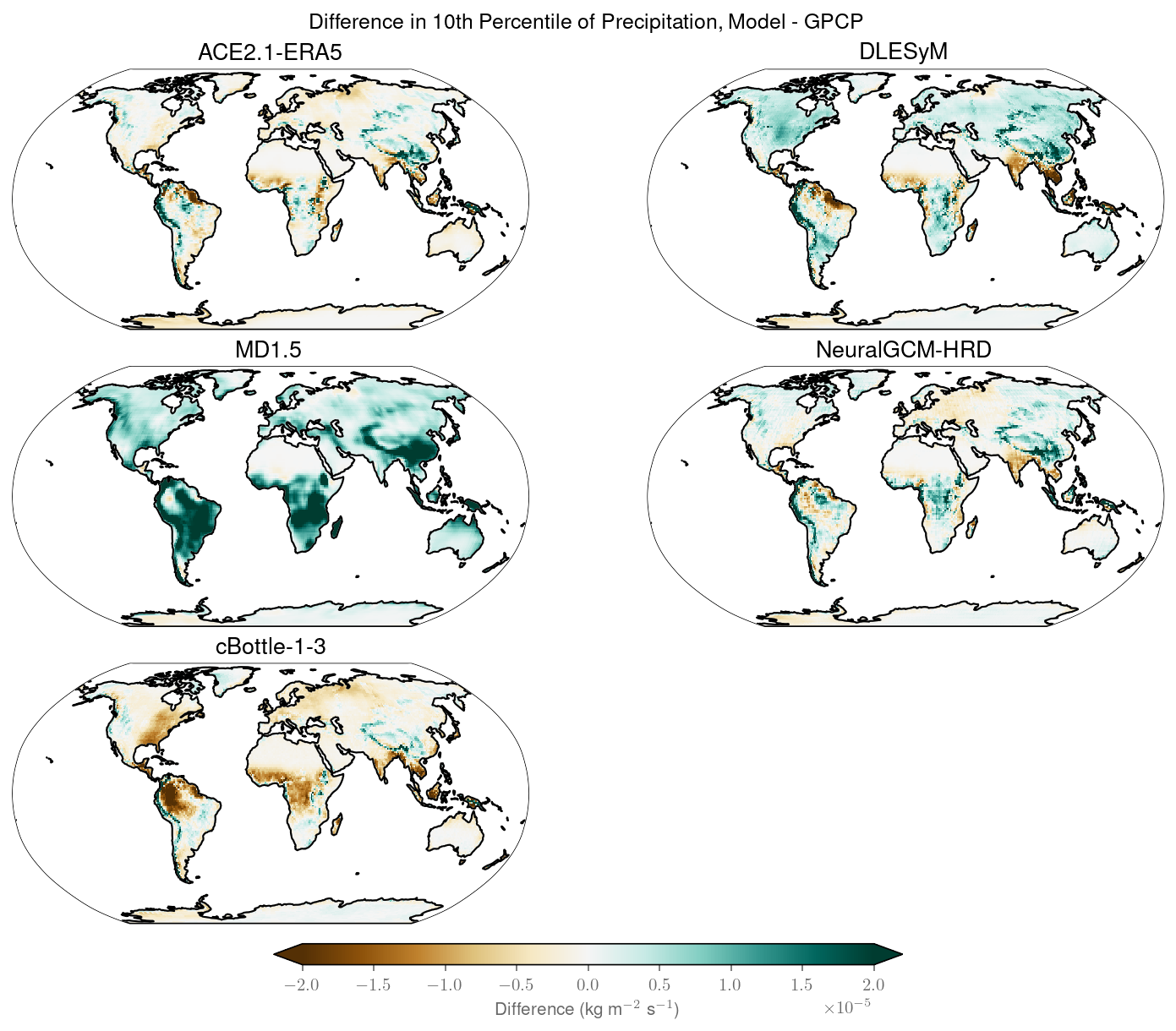}
 \caption{Differences in the 10th percentile of precipitation between AIMIP models and observations.}
\label{SI-Difference10thPercentPrecip}
\end{figure}

\begin{figure}
 \centering
        \includegraphics[width=1\textwidth]{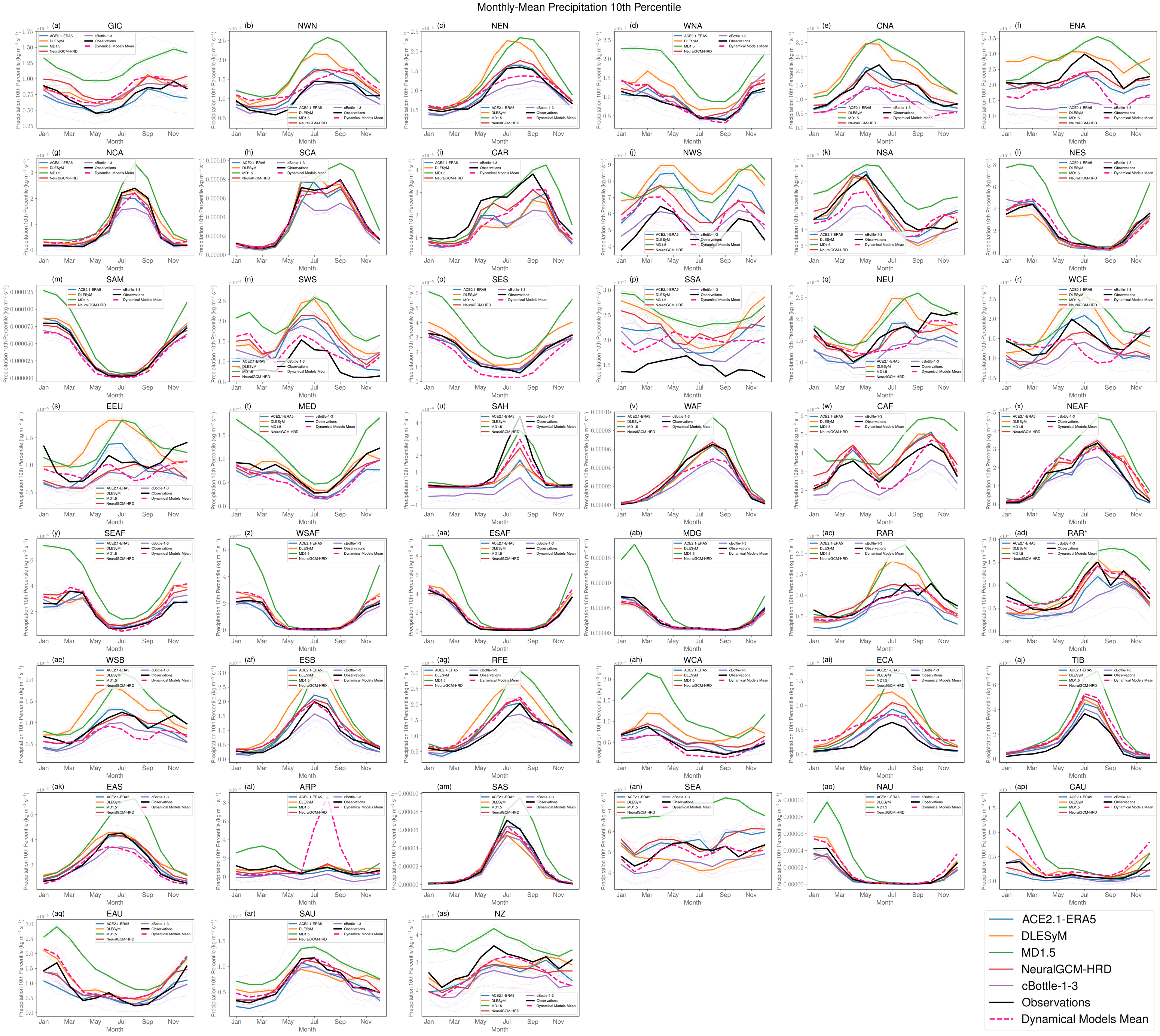}
 \caption{As in Figure 4, but for all regions for the 10th percentile of precipitation in AIMIP.}
\label{SI-AIMIPRegionalAvgPRPercentiles}
\end{figure}

\begin{figure}
 \centering
        \includegraphics[width=1\textwidth]{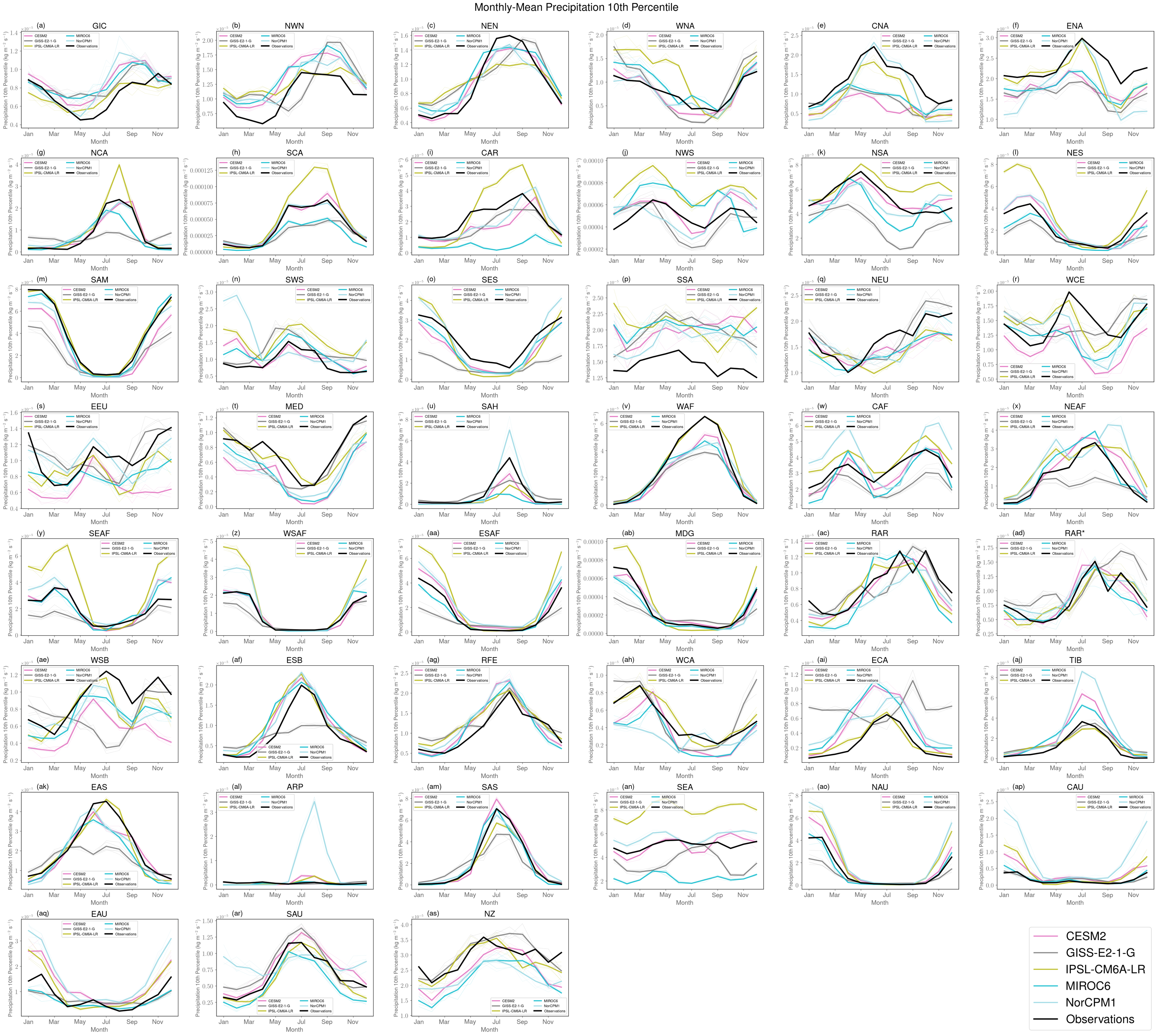}
 \caption{As in Figure 4, but for all regions for the 10th percentile of precipitation in the dynamical models (AMIP).}
\label{SI-RegionalAvgPRPercentilesAMIP}
\end{figure}

\begin{figure}
 \centering
        \includegraphics[width=1\textwidth]{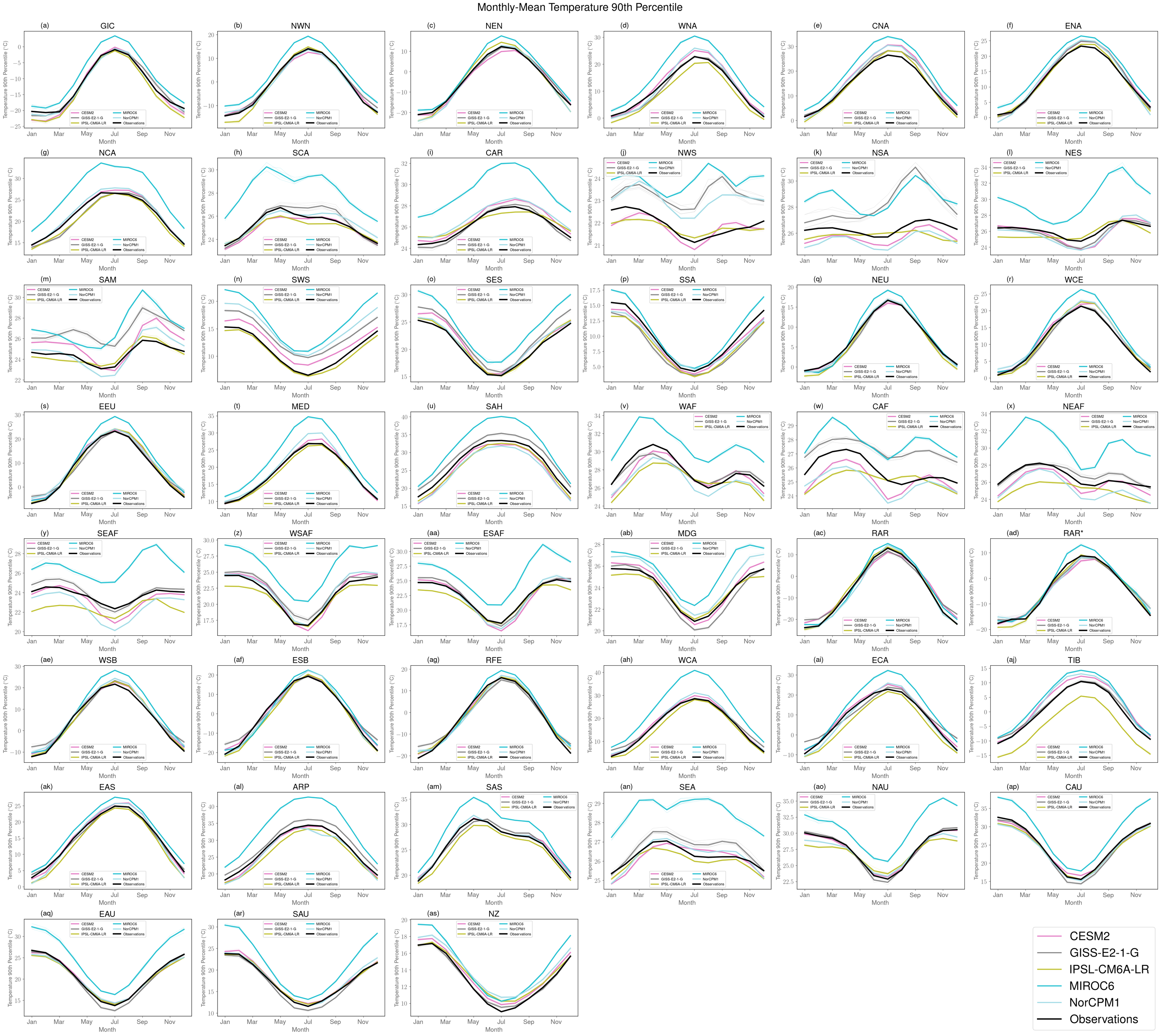}
 \caption{As in Figure 4, but for all regions for the 90th percentile of temperature in the dynamical models (AMIP).}
\label{SI-RegionalAvgTASPercentilesAMIP}
\end{figure}

\begin{figure}
 \centering
        \includegraphics[width=1\textwidth]{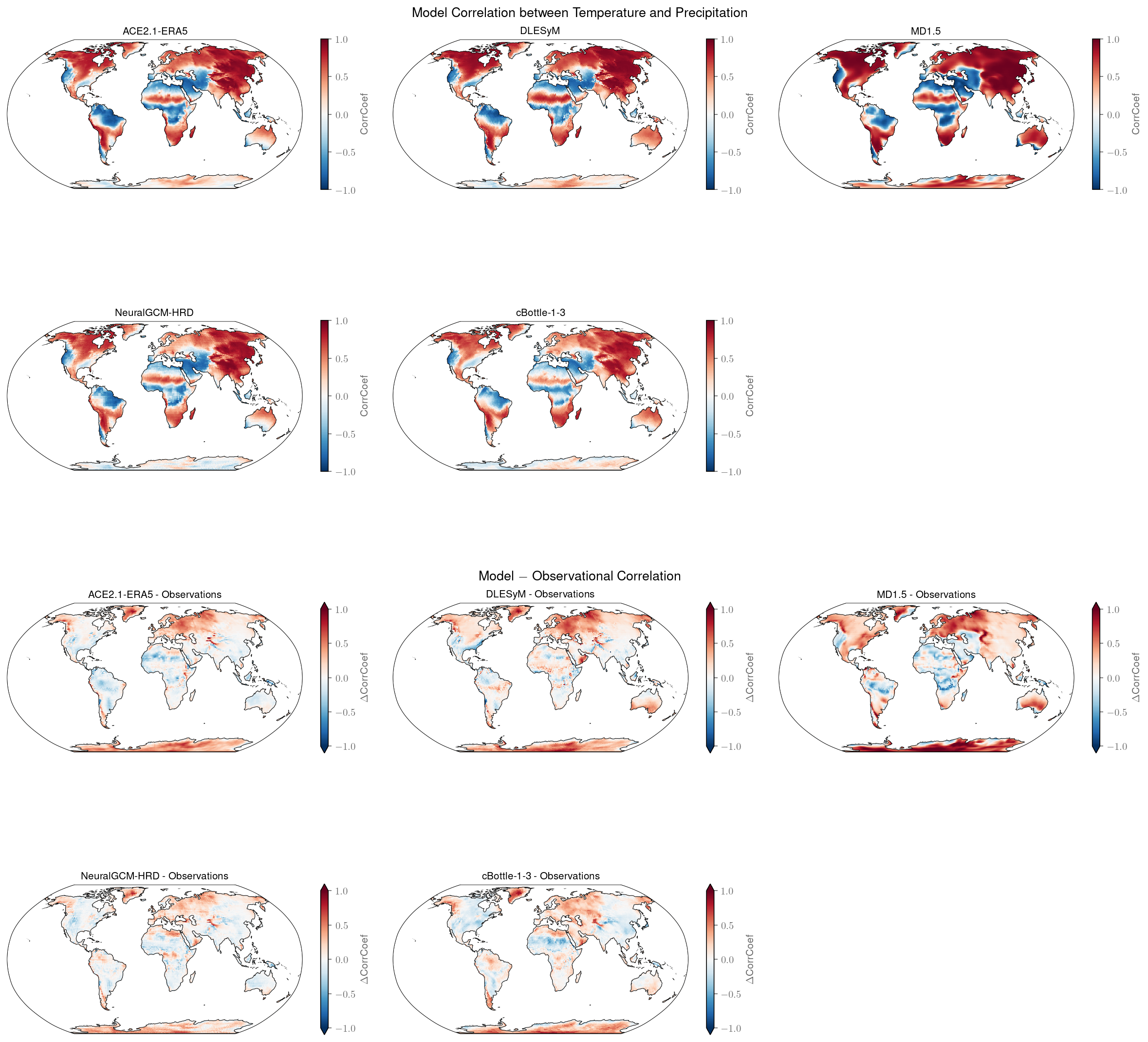}
 \caption{Spearman correlation coefficients between temperature and precipitation values across time and member in each AI climate model.}
\label{SI-AIMIP_Correlations_Training}
\end{figure}

\begin{figure}
 \centering
        \includegraphics[width=1\textwidth]{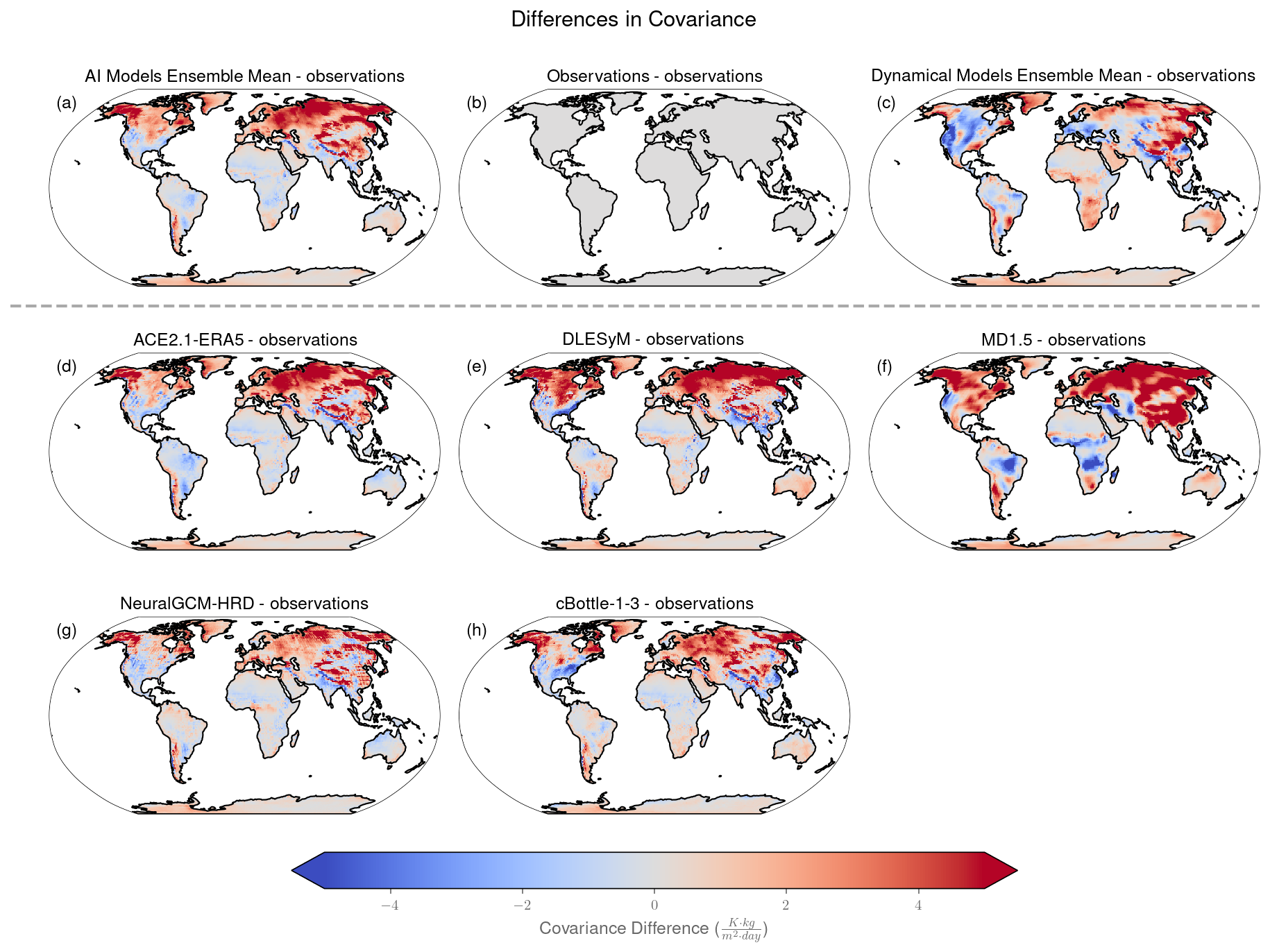}
 \caption{(a) The difference in covariance between the ensemble mean of AI climate models, (b) the difference (0) between covariance of observations and observations, (c) the covariance difference between the ensemble mean of dynamical models and observations, (d-h) the difference in covariance between each AI climate model and observations.}
\label{SI-AIMIP_Covariance_Differences}
\end{figure}

\begin{figure}
 \centering
        \includegraphics[width=1\textwidth]{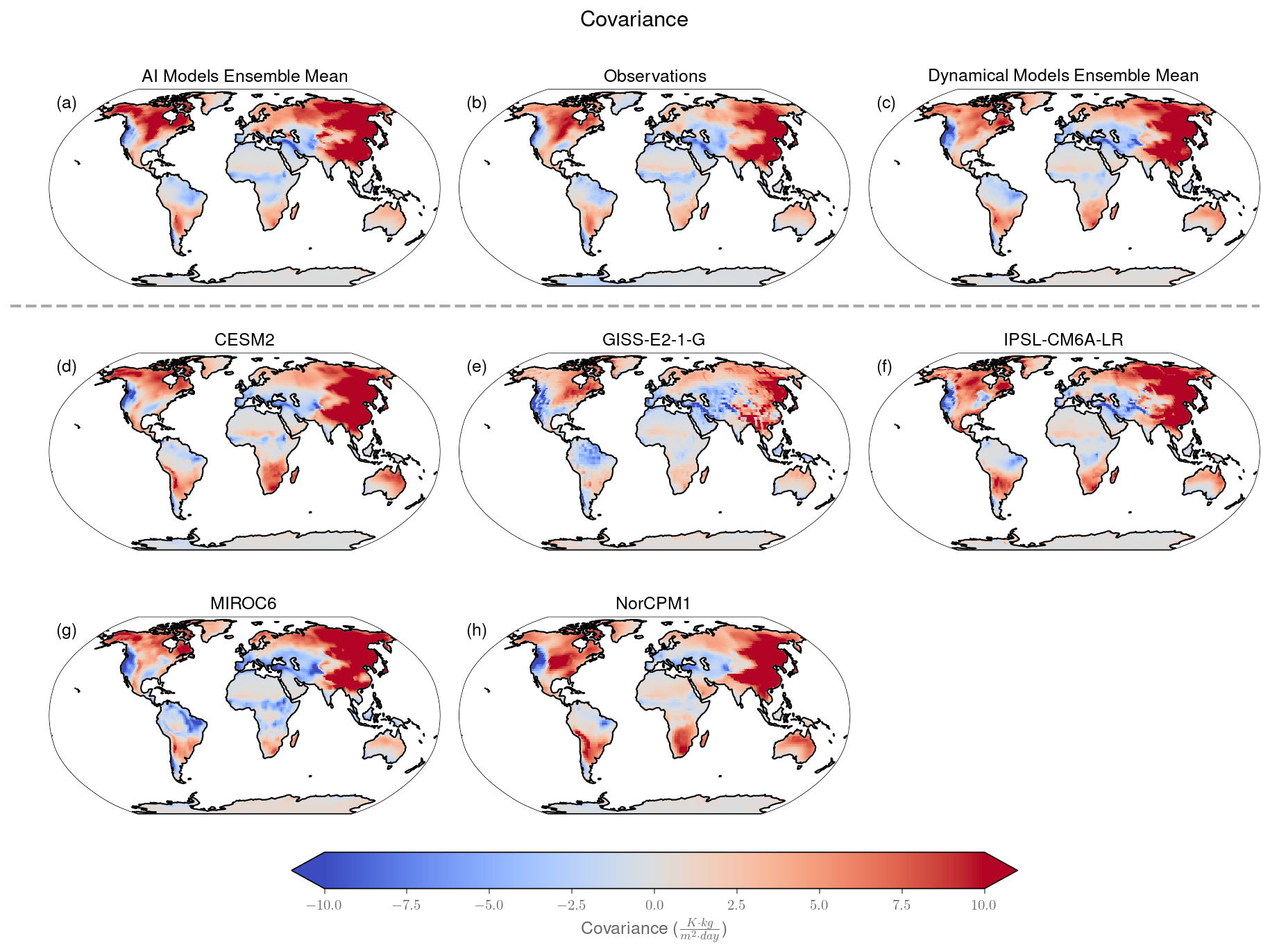}
 \caption{(a-c) Same covariance as Figure 5a-c, covariances for (a) AI climate models, (b) observations, and (c) dynamical models. (d-h) Covariance for each dynamical model.}
\label{SI-AMIP_Covariance}
\end{figure}

\begin{figure}
 \centering
        \includegraphics[width=1\textwidth]{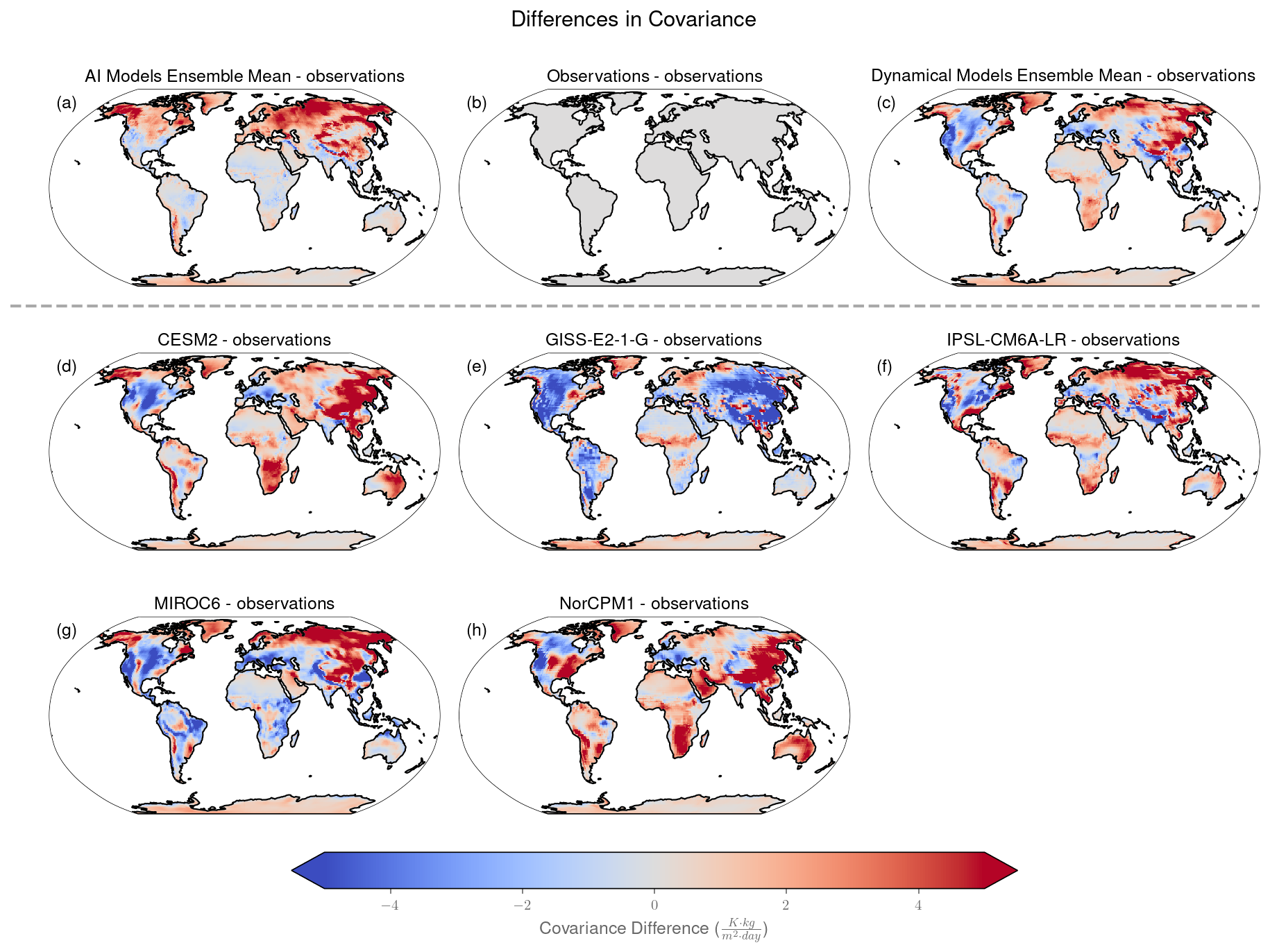}
 \caption{The same as Figure S24, but for the dynamical models.}
\label{SI-AMIP_Covariance_Differences}
\end{figure}

\end{document}